\documentclass[twocolumn,showpacs,preprintnumbers,amsmath,amssymb]{revtex4-2}

\usepackage{afterpage}
\usepackage{graphicx}
\usepackage{color,bm}
\usepackage{multirow}

\begin{document}

\title{
A master equation of forward, mirror and retro lensing} 
\author{Ryuya Kudo}
\email{kudo@ube-k.ac.jp}
\affiliation{
National Institute of Technology, Ube College, 
Yamaguchi, 755-8555, Japan}
\author{Haru Sato}
\email{h25ms115@hirosaki-u.ac.jp}
\author{Hideki Asada} 
\email{asada@hirosaki-u.ac.jp}
\affiliation{
Graduate School of Science and Technology, Hirosaki University,
Aomori, 036-8561, Japan} 
\author{Marcus Werner}
\email{marcus.werner@dukekunshan.edu.cn}
\affiliation{Zu Chongzhi Center, Duke Kunshan University, Kunshan, Jiangsu Province, China 215316}
\date{\today}

\begin{abstract} 
Gravitational lensing admits mirror and retro configurations in the strong deflection regime, in addition to the usual forward configuration. In this paper, we consider the static, spherically symmetric, asymptotically flat case, and show that these three configurations can be described in a unified manner by one master equation, expressed in terms of the angular diameter distances between the observer, lens, and source. By introducing the corresponding relationships between these and the projected distances between the observer, lens plane, and source plane, we derive distinct lens equations for the forward, mirror, and retro configurations. We also investigate corresponding small angle approximations, and show that the image positions of forward, mirror, and retro configurations generically cannot mimick each other for the same lens model.
\end{abstract}


\maketitle

\section{Introduction}
Gravitational lensing plays a significant role in modern cosmology and gravitational physics 
\cite{SEF,Petters,Dodelson,Keeton}.
In particular, the Event Horizon Telescope has opened a new window 
for observing relatively strong deflection effects near black holes 
\cite{EHT2019,EHT2022}. So far, lensing systems have been studied primarily in the usual forward configuration, that is, with the lens located in between the observer and source (cf. Fig. \ref{fig-Ohanian}). 

From a theoretical point of view, however, two other configurations can also arise, which may play a role in more unusual situations of gravitational lensing: one configuration is called mirror lensing 
\cite{Eiroa2005}, with source in between the observer and lens (cf. Fig. \ref{fig-Ohanian}); the other one is referred to as retro lensing \cite{Holz,Eiroa2004}, with the observer located in between the source and lens (cf. Fig. \ref{fig-Ohanian}). Since both mirror lensing and retro lensing require large deflection angles, such situations are expected to arise in the strong deflection regime of relativistic lensing, with the light ray passing close by a compact lens.

Thus, it is clear that any ordering of the observer, lens, and source can be described by one of the forward, mirror, and retro configurations, which have been studied so far by using distinct lens equations \cite{Eiroa2005, Tsukamoto2017, Yu2021, Tsukamoto2023}. This raises the question whether there is a unified formalism, or master equation, that covers all three configurations. The main purpose of the present paper is to show that such a master equation does indeed exist, in particular for a static, spherically symmetric spacetime that is asymptotically flat.

This paper is organized as follows. After introducing the master equation in Section II, we shall discuss the derivation of distinct forward, mirror and retro lens equations 
by examining the relationships between angular diameter distances in Section III. Then in Section IV, we study the corresponding small angle approximations and investigate, in Section V, whether forward, mirror and retro configurations 
can reproduce the same image positions 
when the lens position is unknown 
but the lens model is fixed, 
and conclude that such mimicking does not arise generically. Brief concluding remarks are given in Section V. 

\section{Master equation}
\subsection{Setup}

Let us begin by considering a light ray from a point-like source $S$ to the observer $O$ deflected by a massive, compact lens $L$, such that the spacetime is static, spherically symmetric, and asymptotically flat, and $S$ and $O$ are assumed to be in the asymptotically flat region. Here, the deflection angle of light is understood as the Euclidean angle between the asymptotes of the spatial light ray at $S$ and $O$ and is denoted 
by $\hat\alpha$. This can be calculated e.g. by using Weinberg's method 
for asymptotic $S$ and $O$ \cite{Weinberg} and various extensions, and also by using a method based on the Gauss-Bonnet theorem and the so-called optical metric. Regarding the latter, we refer the interested reader to \cite{Gibbons2008,Ishihara2016, Ishihara2017}
as well as
\cite{Takizawa2020, Ono2017,Huang,Takahashi2023} 
for recent extensions to asymptotically non-flat spacetimes 
as well as stationary, axisymmetric spacetimes. Also, we shall consider generic configurations of $O$, $L$, and $S$, giving rise to regular lensed images, unless noted otherwise.

Given these assumptions, we can without loss of generality restrict to the 2-dimensional orbital plane of the light ray containing $O$, $L$, and $S$, and then enumerate four conditions from the light ray geometry that will be needed in order to set up the desired master equation.

\begin{figure}
\includegraphics[width=8.6cm]{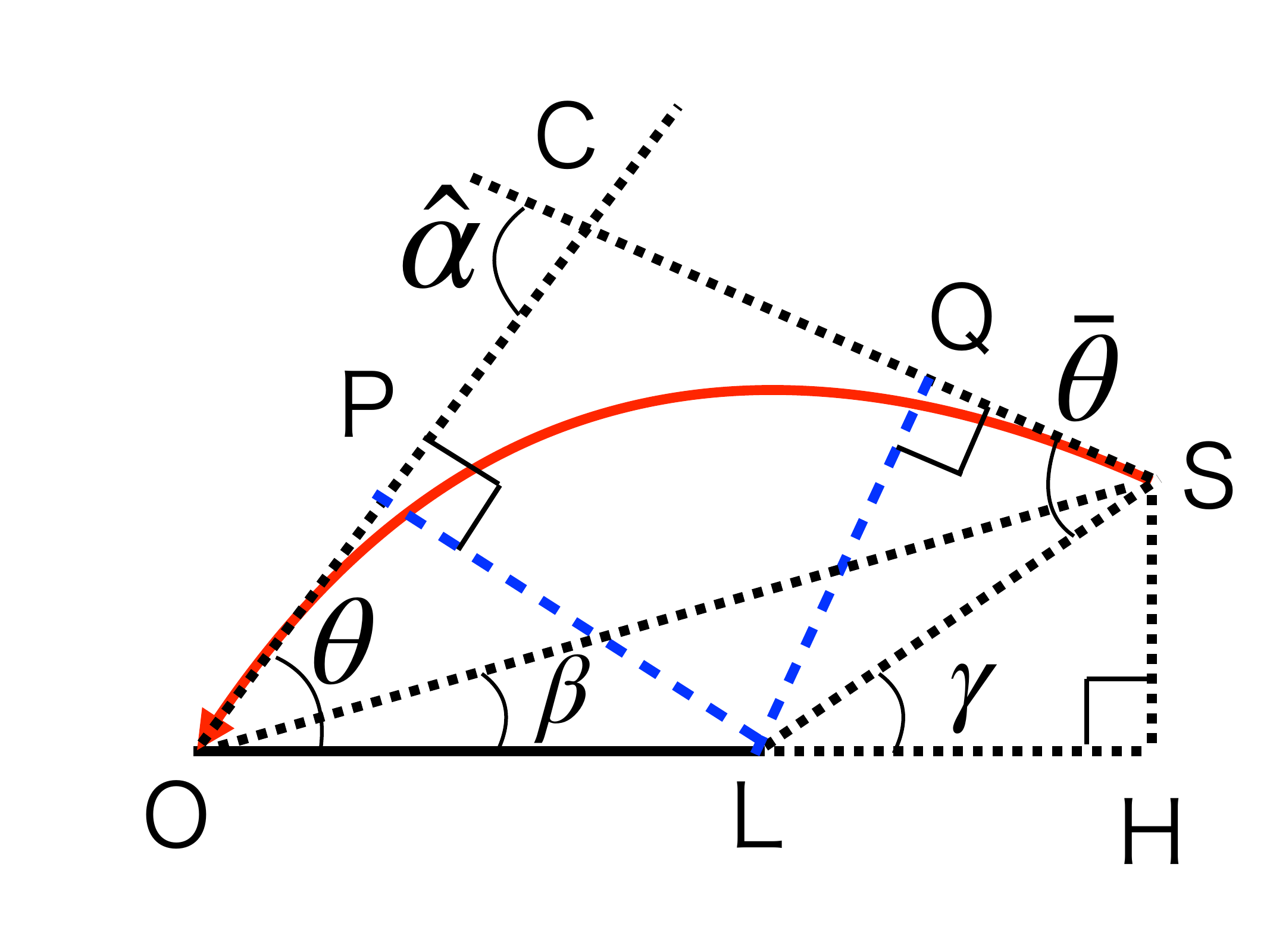}
\includegraphics[width=8.6cm]{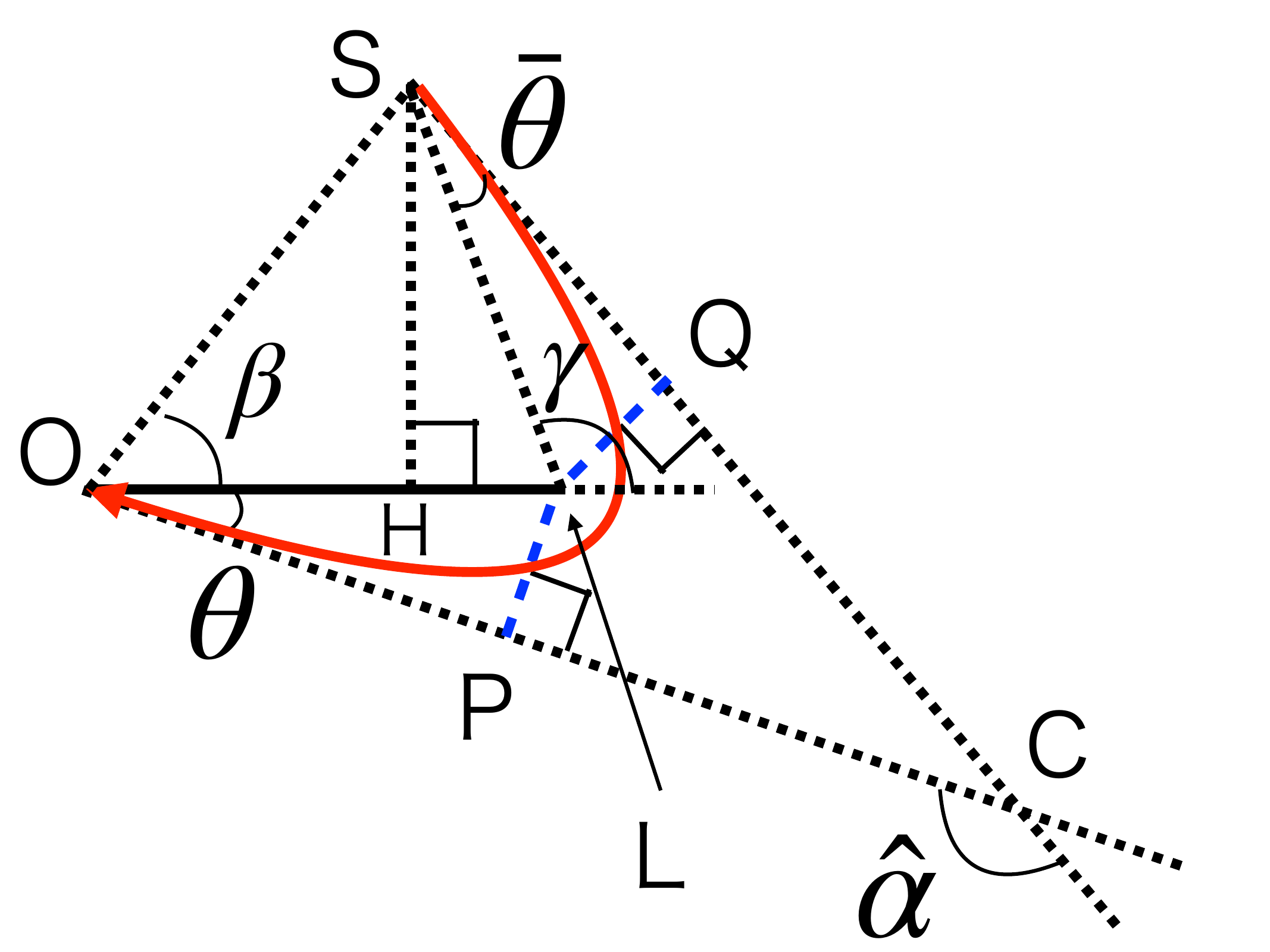}
\includegraphics[width=8.6cm]{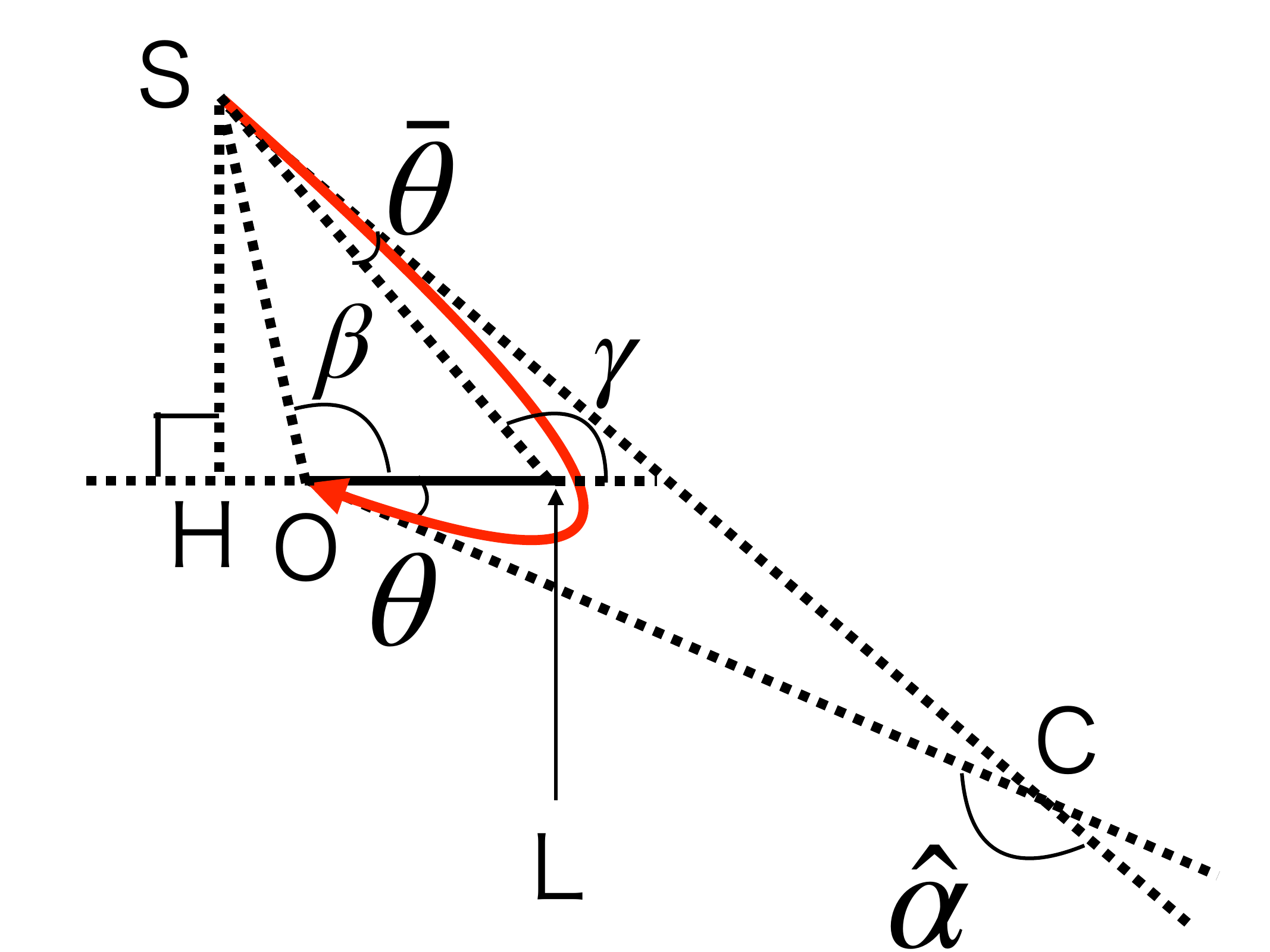}
\caption{
A quadrilateral $LOCS$, where 
$0 < |\hat\alpha| < \pi$ (mod $2\pi$).
Top: 
A quadrilateral $LOCS$ ($O$-$L$-$S$ ordering from the left to the right). 
A light ray is denoted by a solid (red in color) curve. 
A line $LP$ means a vertical line to a tangent to a light ray at $O$, 
while another line $LQ$ is a vertical line to a tangent to a light ray at $S$. 
Middle: 
A quadrilateral $LOCS$ in a mirror lens ($O$-$S$-$L$ ordering). 
Note that $-\pi/2 <\theta = -|\theta| <0$ and 
$-\pi < \hat\alpha = -|\hat\alpha| < 0$. 
Bottom: 
A quadrilateral $LOCS$ in a retro lens ($S$-$O$-$L$ ordering). 
Note that $-\pi/2 <\theta = -|\theta| <0$ and 
$-\pi < \hat\alpha = -|\hat\alpha| < 0$.}
\label{fig-Ohanian}
\end{figure}

First, the interior angle sum in a quadrilateral turns out to be a useful tool for describing a light ray in a flat spatial (Euclidean) background, and is referred to as Ohanian's relation \cite{Ohanian}. Figure \ref{fig-Ohanian} shows a quadrilateral, where the point $C$ is the intersection point of two tangent lines to the light ray at $O$ and $S$, and the angle between the two tangents at $C$ is the deflection angle of light $\hat\alpha$. The angle at $L$ from the optical axis $OL$ to $S$ is denoted by $\gamma$, and the interior angle at $S$ is denoted by $\bar\theta$. 
Since the sum of the interior angles of a quadrilateral 
in a flat space is $2\pi$, we thus obtain Ohanian's relation for $LOCS$,
\begin{align}
\theta + \bar\theta - \hat\alpha - \gamma = 0 .
\label{eq-Ohanian}
\end{align}

Moreover, we can exploit conservation of energy and angular momentum of a photon in a static and spherically symmetric spacetime, yielding an equation for the impact parameter, as follows. Let the angular diameter distances from the observer to the lens, from the observer to the source, and from the lens to the source 
be denoted by 
$d_L$, $d_S$ and $d_{LS}$, respectively. Then from Figure \ref{fig-Ohanian}, 
the impact parameter of the light ray is given both by the length of the line segment $LP$ and the line segment $LQ$, whence  
\begin{align}
d_L \sin\theta = d_{LS} \sin\bar\theta . 
\label{impact}
\end{align}

Next, we state two geometric conditions involving the unlensed (intrinsic) direction of $S$ indicated by the angle $\beta$ measured from the optical axis, that is, the angle between $OL$ and $OS$. For a spherically symmetric lens as assumed, we can choose $\beta > 0$ 
without loss of generality. This excludes the singularity $\beta = 0$ ($\gamma=0$) for which an Einstein ring (or rings) emerges, violating the regularity condition of lensed images
\cite{SEF,Petters,Dodelson,Keeton}, and for which the quadrilateral $LOCS$ in Ohanian's relation becomes degenerate. Now from the length of $SH$, 
$d_S \sin\beta = d_{LS} \sin\gamma$, 
which leads to 
\begin{align}
\sin\gamma = \frac{d_S}{d_{LS}} \sin\beta . 
\label{singamma}
\end{align}
From the length of $LH$, furthermore, 
$d_{LS} \cos\gamma = d_S \cos\beta - d_L$, 
which is rearranged as 
\begin{align}
\cos\gamma = \frac{d_S \cos\beta - d_L}{d_{LS}} . 
\label{cosgamma}
\end{align}

\begin{figure}
\includegraphics[width=8.6cm]{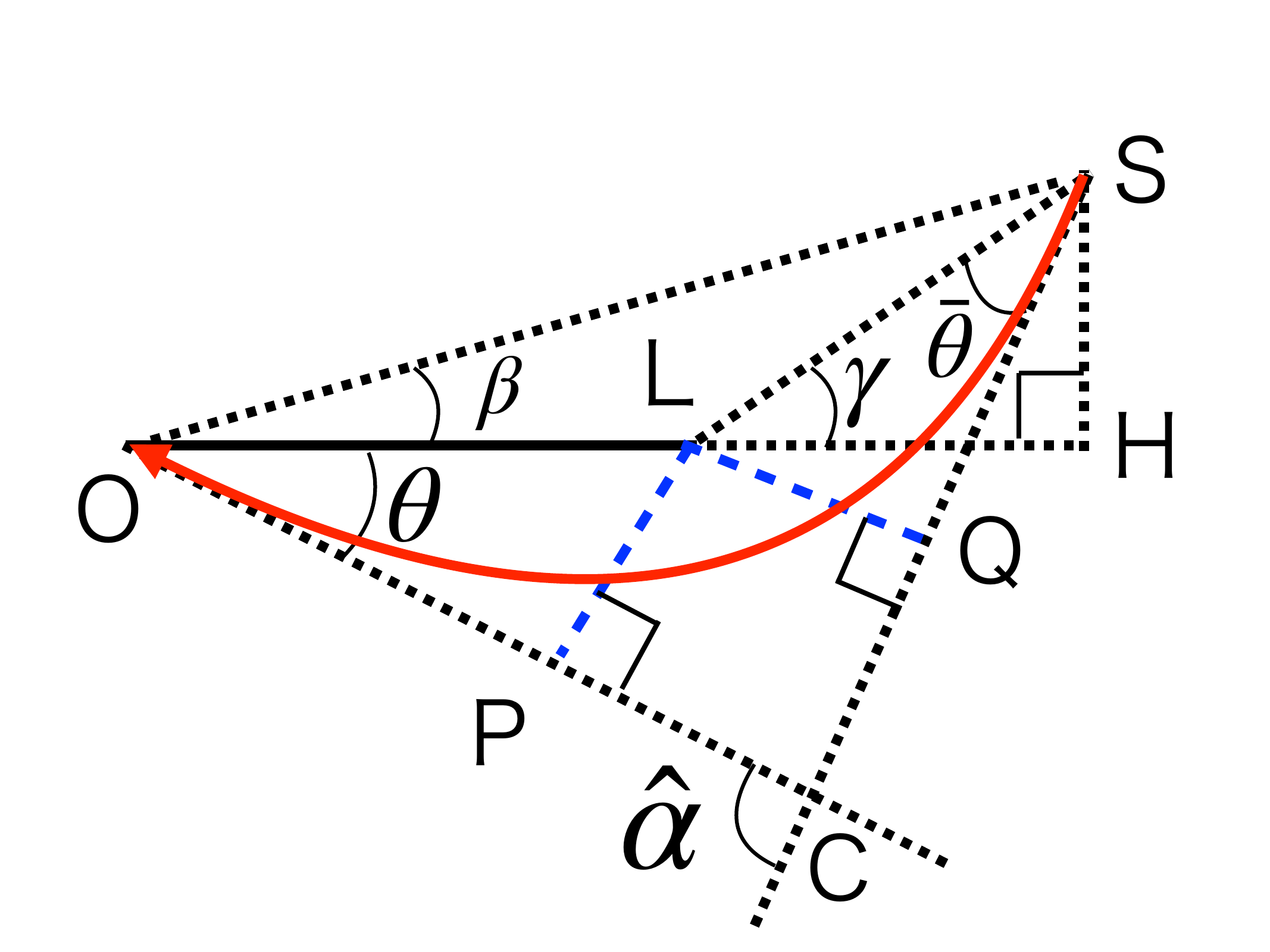}
\includegraphics[width=8.6cm]{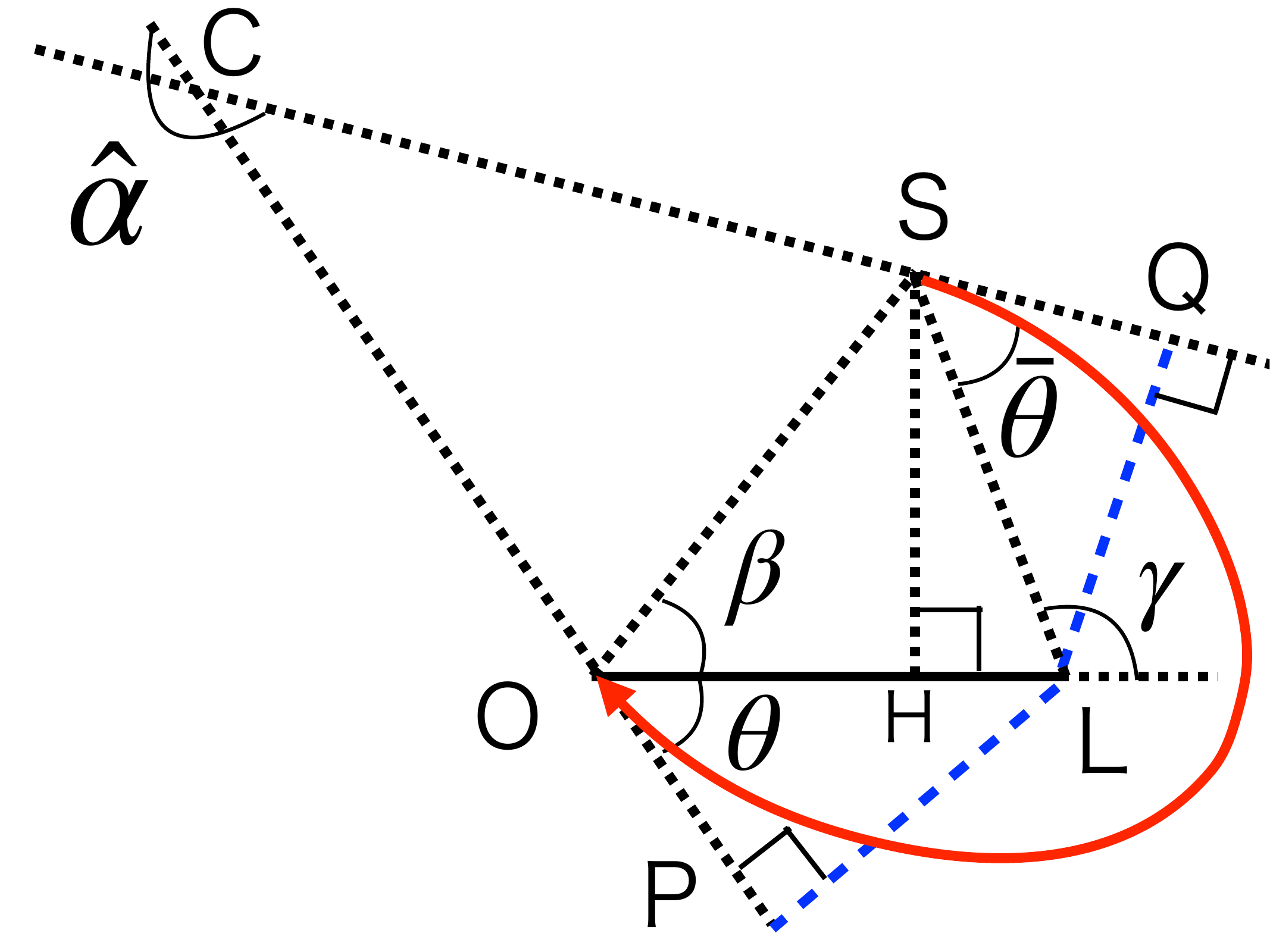}
\includegraphics[width=8.6cm]{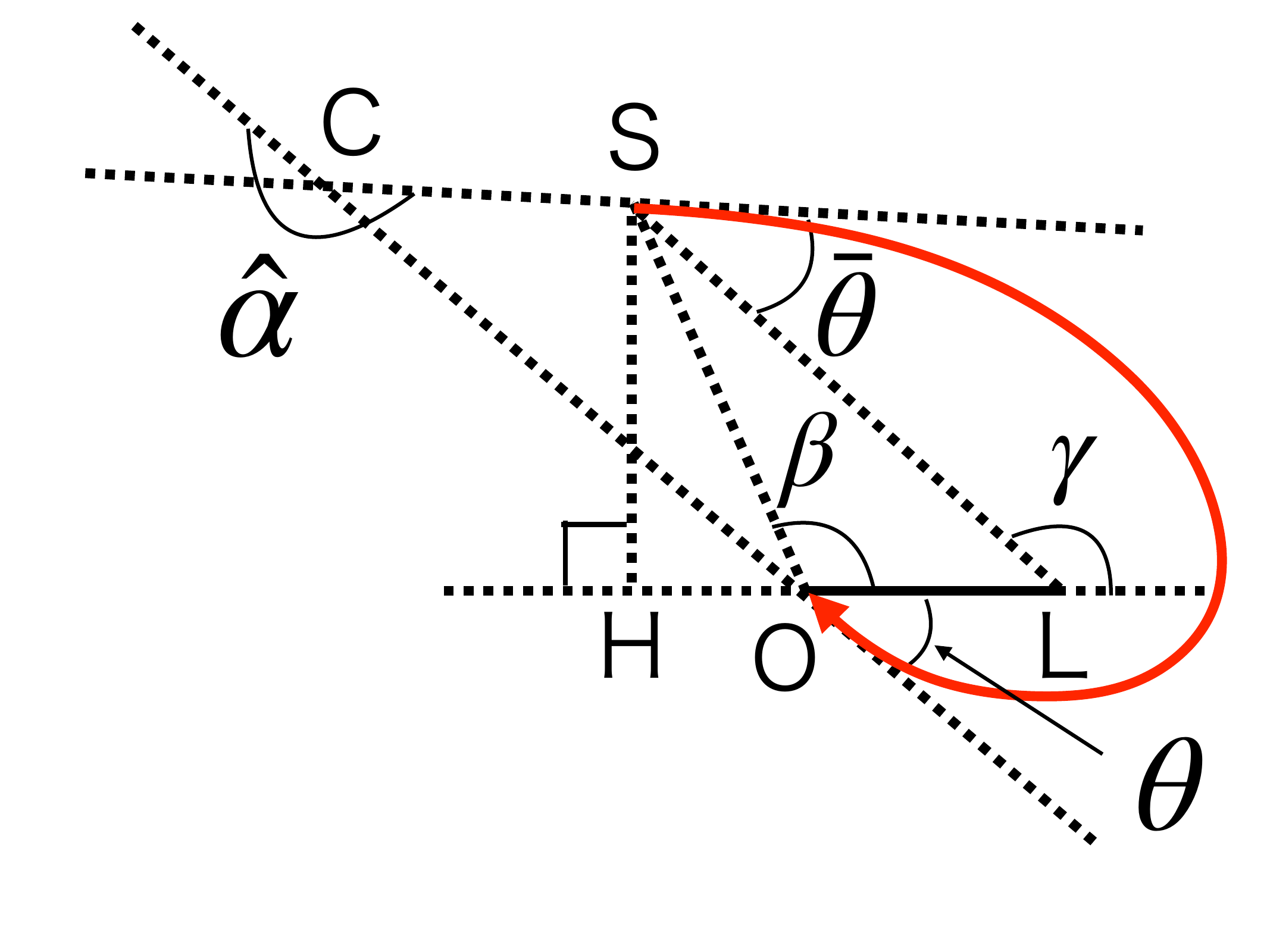}
\caption{
A quadrilateral $LOCS$, where 
$\pi < |\hat\alpha| < 2\pi$ (mod $2\pi$).
Top: 
A quadrilateral $LOCS$ ($O$-$L$-$S$ ordering from the left to the right).
A light ray is denoted by a solid (red in color) curve. 
A line $LP$ means a vertical line to a tangent to a light ray at $O$, 
while another line $LQ$ is a vertical line to a tangent to a light ray at $S$. 
Middle: 
A quadrilateral $LOCS$ in a mirror lens ($O$-$S$-$L$ ordering). 
Note that $-\pi/2 <\theta = -|\theta| <0$ and 
$-2\pi < \hat\alpha = -|\hat\alpha| < -\pi$.
Bottom: 
A quadrilateral $LOCS$ in a retro lens ($S$-$O$-$L$ ordering). 
Note that $-\pi/2 <\theta = -|\theta| <0$ and 
$-2\pi < \hat\alpha = -|\hat\alpha| < -\pi$.}
\label{fig-Ohanian-2}
\end{figure}

\begin{figure}
\includegraphics[width=8.6cm]{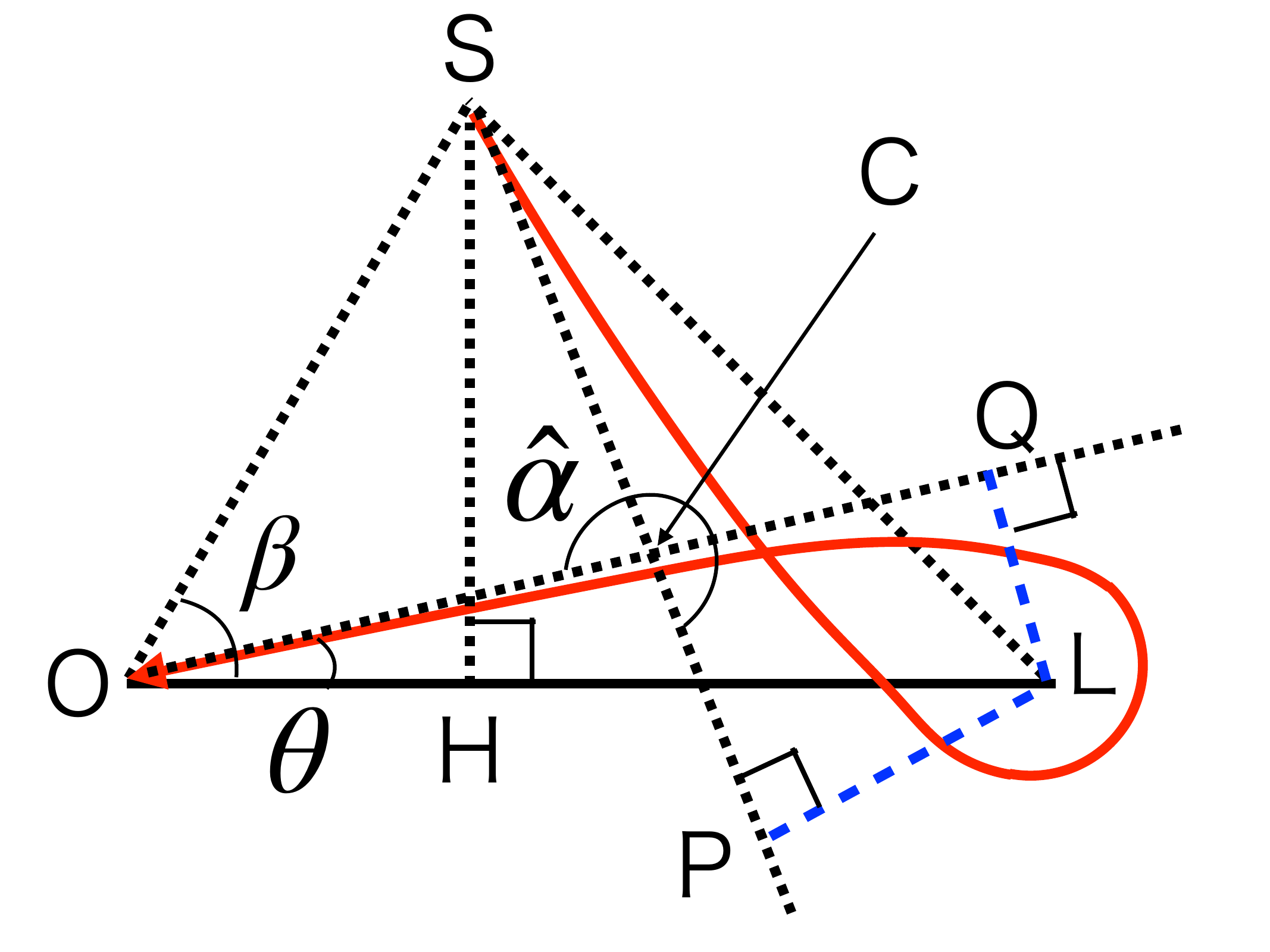}
\includegraphics[width=8.6cm]{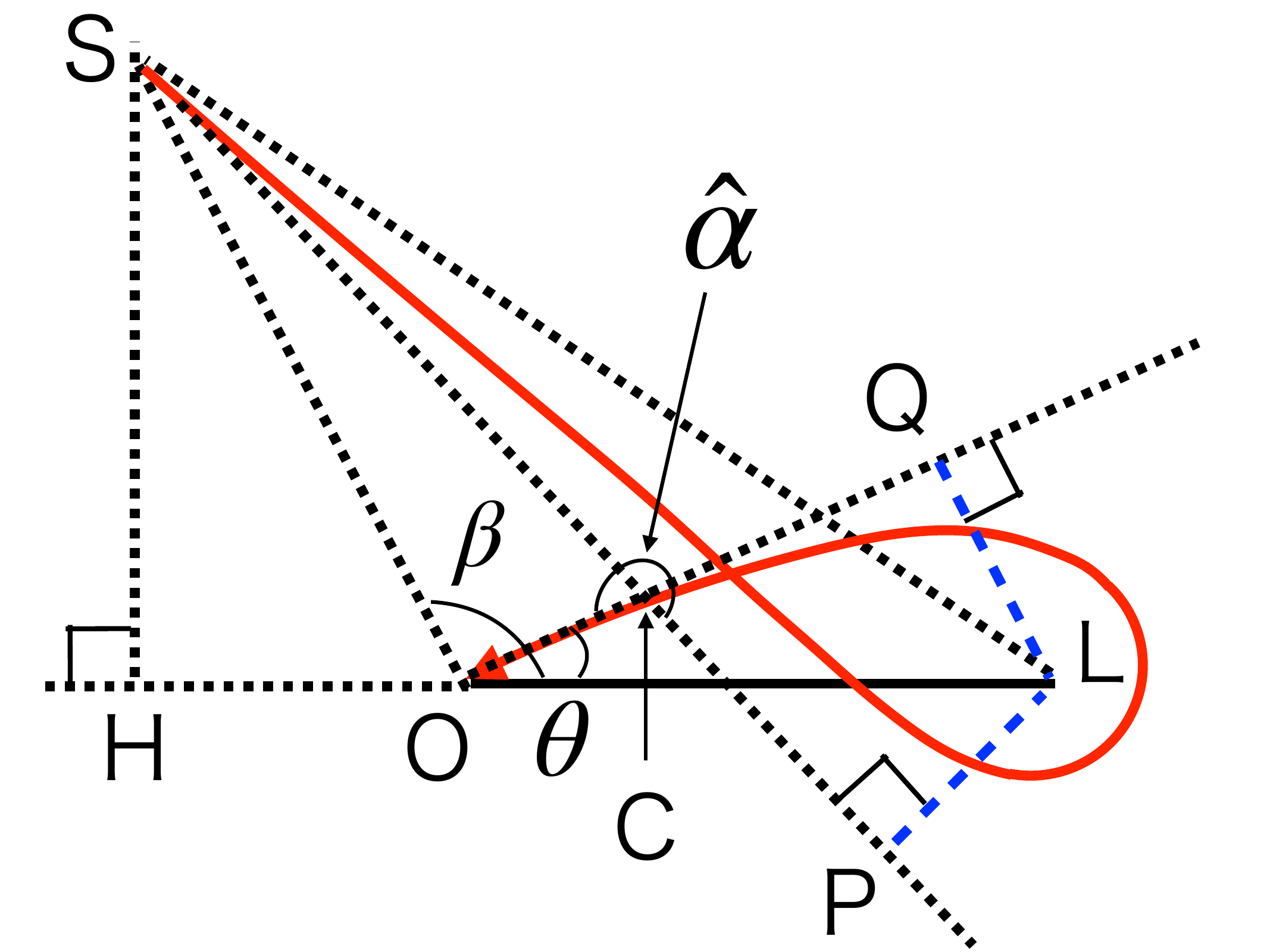}
\caption{
A quadrilateral $LOCS$ for 
the mirror and retro lenses, where $\hat\alpha$ 
has the same sign as $\beta$, 
while $\hat\alpha$ has the opposite sign 
for the mirror and retro cases 
in Figure \ref{fig-Ohanian-2}. 
Top: Mirror lens. 
Bottom: Retro lens. 
}
\label{fig-Ohanian-3}
\end{figure}

From those four conditions, we can now derive a lens equation, as follows: solving Eq. (\ref{eq-Ohanian}) for $\bar\theta$ and substituting this into Eq. (\ref{impact}) yields
\begin{align}
d_L \sin\theta 
= d_{LS} [\sin(\hat\alpha - \theta) \cos\gamma 
+ \cos(\hat\alpha - \theta) \sin\gamma] . 
\label{impact2}
\end{align}
Then using Eqs. (\ref{singamma}) and (\ref{cosgamma}) 
on the right-hand side of Eq. (\ref{impact2}), the desired result is obtained after rearrangement, 
\begin{align}
d_S \sin(\hat\alpha -\theta + \beta) 
= d_L [\sin\theta + \sin(\hat\alpha - \theta)] .
\label{lenseq}
\end{align}

\subsection{Configuration independence}

This lens equation (\ref{lenseq}) does not depend upon the ordering of $O$, $L$, and $S$, that is, it holds for any of the forward, mirror and retro configurations, as shown below. Moreover, it is valid not only for small angle approximations but also in the strong deflection regime. Hence, we shall refer to it as the master equation for lensing in the static, spherically symmetric, and asymptotically flat case.

First, let us verify that Eq. (\ref{lenseq}) holds not only in the standard forward configuration with $O$-$L$-$S$ ordering, but also in the mirror configuration with $O$-$S$-$L$ ordering shown in Figure \ref{fig-Ohanian} (middle panel): the quadrilateral $LOCS$ is concave, and the sum of the inner angles remains $2\pi$. From Figure \ref{fig-Ohanian}, therefore, Ohanian's relation still holds as Eq. (\ref{eq-Ohanian}). 
Note that the interior angle at $L$ in the quadrilateral 
is $\pi + |\gamma| = \pi + \gamma$, 
where $\gamma$ is positive since $\gamma$ is on the opposite side of $\theta$ 
with respect to the optical axis $OL$. 
Eqs. (\ref{impact}), (\ref{singamma}) and (\ref{cosgamma}) are also unchanged. 
Therefore, Eq. (\ref{lenseq}) holds as well.

Next, we shall see that Eq. (\ref{lenseq}) holds also in the $S-O-L$ ordering for the retro configuration,
shown in Figure \ref{fig-Ohanian} (bottom panel). 
In the same way as for the mirror configuration, 
we find that Ohanian's relation still holds as Eq. (\ref{eq-Ohanian}), 
noting that 
the inner angle at $L$ in the quadrilateral 
is once again $\pi + |\gamma| = \pi +\gamma$ for positive $\gamma$. 
Eqs. (\ref{impact}), (\ref{singamma}) and (\ref{cosgamma}) are also unchanged. 
Therefore, we arrive at Eq. (\ref{lenseq}) once again.

Furthermore, let us consider the relative position of the intersection point $C$. Similarly to Figure \ref{fig-Ohanian}, the relations of the impact parameter, height $SH$ and length $OH$
remain unchanged for the case of
$\pi < |\hat\alpha| < 2\pi$ (mod $2\pi$) 
shown in Figure \ref{fig-Ohanian-2}. 
Eqs. (\ref{impact}), (\ref{singamma}) and (\ref{cosgamma}), and hence the master equation, 
still hold.

Finally, note that for the mirror and retro configurations shown in Figures \ref{fig-Ohanian} and \ref{fig-Ohanian-2}, 
$\hat\alpha$ has the opposite sign of $\beta$, 
since the light rays are clockwise. Of course, spherical symmetry would allow rotation about the optical axis, however, we can also check whether the relative sign of $\hat{\alpha}$ and $\beta$ has an effect: Figure \ref{fig-Ohanian-3} displays mirror and retro configurations where $\hat\alpha$ and $\beta$ have the same sign, that is, the light rays are counter-clockwise. But, once again, we obtain Eq. (\ref{lenseq}) because Eqs. (\ref{impact}), (\ref{singamma}) and (\ref{cosgamma}) hold.

As a result, we arrive at Eq. (\ref{lenseq}) for all three configurations. To see why (\ref{lenseq}) is order-agnostic, recall that both the horizontal length $LH$ along the optical axis $OL$, and $SH$ perpendicular to the optical axis (cf. Figure \ref{fig-Ohanian}) are taken into account in the derivation of the master equation. In other words, using {\it both} $\cos\gamma$ and $\sin\gamma$ 
in Eqs. (\ref{singamma}) and (\ref{cosgamma}) is sufficient to specify the quadrant where $S$ is located relative to $O$ and $L$, thus covering all configurations \footnote{See e.g. Eq. (6) of Reference \cite{Bozza2006}, which is a forward lens equation obtained by using Eq. (\ref{singamma}) for $\sin\gamma$ but assuming a positive $\cos\gamma$ as $\cos\gamma = \sqrt{1 - \sin^2\gamma}$.}.

\subsection{Strong deflection}
\begin{figure}
\includegraphics[width=8.6cm]{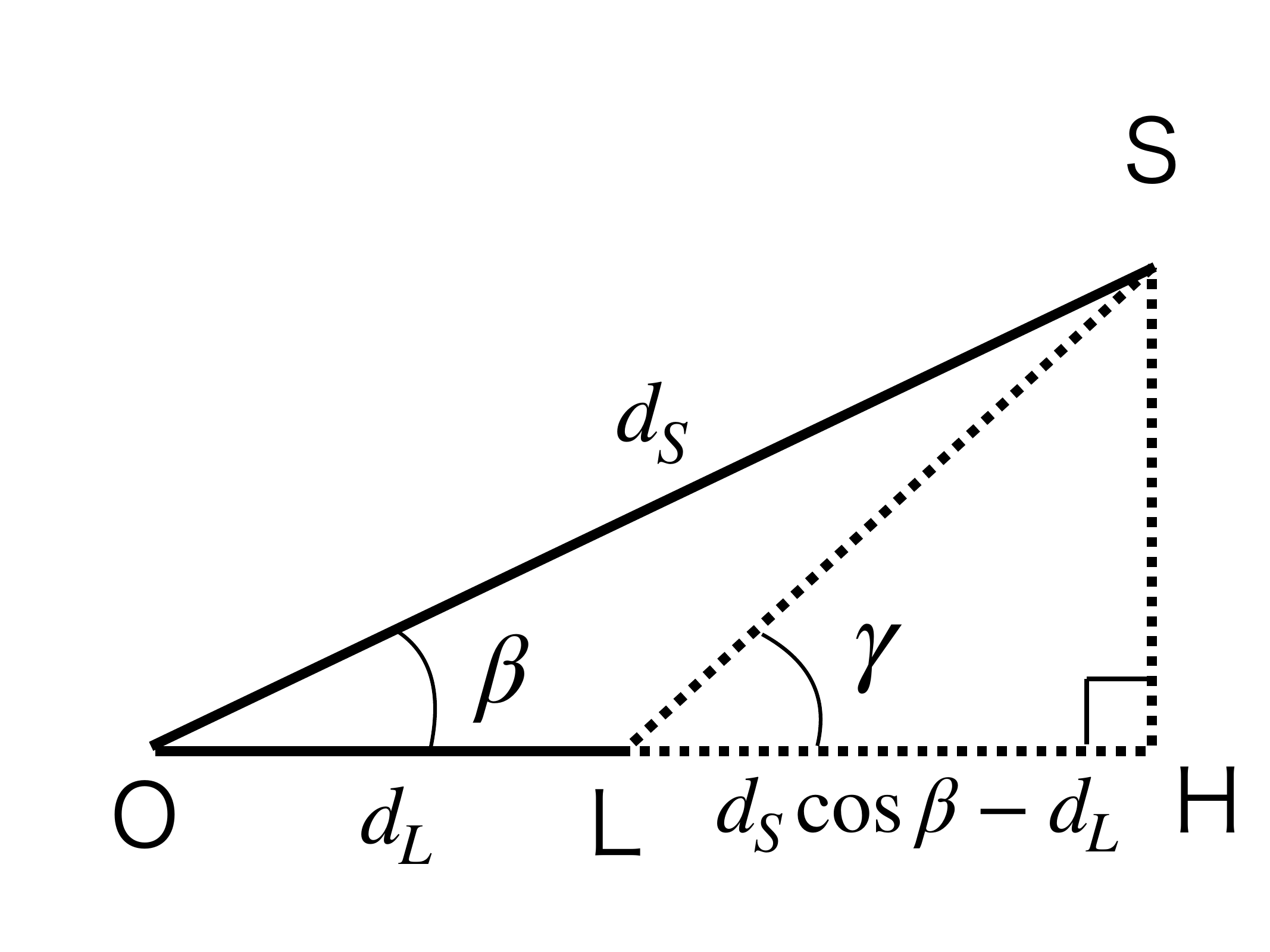}
\caption{
Relation between $\beta$ and $\gamma$ 
in terms of $d_L$ and $d_S$. 
}
\label{fig-gamma}
\end{figure}

Equation (\ref{lenseq}) can also be rewritten in terms of $\gamma$ as follows, using trigonometric identities,
\begin{align}
\sin(\hat\alpha - \theta + \gamma) =  \frac{d_L}{d_{LS}} \sin\theta ,
\label{lenseq2}
\end{align}
where 
$\gamma$ can be calculated from
\begin{align}
\cos\gamma = \frac{d_S \cos\beta - d_L}{\sqrt{(d_L)^2 +(d_S)^2 - 2 d_L d_S \cos\beta}} , 
\notag\\
\sin\gamma = \frac{d_S \sin\beta}{\sqrt{(d_L)^2 +(d_S)^2 - 2 d_L d_S \cos\beta}} , 
\label{gamma}
\end{align}
and 
$(d_L)^2 +(d_S)^2 - 2 d_L d_S \cos\beta = (d_{LS})^2$ 
in the Euclidean background
is used for Eqs. (\ref{singamma}) and (\ref{cosgamma}). 
See Figure \ref{fig-gamma} for Eq. (\ref{gamma}). 
Now solving Eq. (\ref{lenseq2}),
\begin{align}
\hat\alpha - \theta + \gamma =  \arcsin\left( \frac{d_L}{d_{LS}} \sin\theta \right),
\label{lenseq3}
\end{align}
we note that, in the strong deflection regime of a relativistic lens with a photon sphere, 
$\hat\alpha$ can diverge on the left-hand side of Eq. (\ref{lenseq3}), 
while the other terms $\theta$ and $\gamma$ remain finite. 
The arcsine function in the right hand side of Eq. (\ref{lenseq3}) 
takes the principal value $\pm n \pi$ for an integer $n$. 
Therefore, Eq. (\ref{lenseq3}) 
can have multiple roots $\theta$ that correspond to light rays with a higher winding number.

\section{Forward, mirror and retro lensing}
In this section, we shall examine how Eq. (\ref{lenseq}) gives rise to distinct forward, mirror and retro lens equations. 
In order to distinguish the forward, mirror and retro configurations, 
we define the lens plane (or source plane) 
as the two-dimensional plane perpendicular to the optical axis $OL$ 
and intersecting the point $L$ (or $S$). 
Let $D_L$, $D_S$ and $D_{LS}$ denote the angular diameter distances from the observer to the lens plane, from the observer to the source plane, 
and from the lens plane to the source plane, respectively. Then, by setup, we have $d_L = D_L$, 
while $d_S \neq D_S$ and $d_{LS} \neq D_{LS}$ in general.

\subsection{Forward configuration}
In the forward configuration, the lens is between the observer and source. 
In the Euclidean background, therefore, 
$D_S = D_L + D_{LS}$. 
From the length of a line $OH$, 
$D_S = d_S \cos\beta$. 
By substituting this relation into $d_S$ in Eq. (\ref{lenseq}), 
we obtain
\begin{align}
D_S \sin(\hat\alpha -\theta + \beta) 
= D_L \cos\beta [\sin\theta + \sin(\hat\alpha - \theta)] , 
\label{lenseq-F}
\end{align}
where 
$d_L = D_L$ is used.  
Eq. (\ref{lenseq-F}) is a forward lens equation in terms of the lens and source planes. Eq. (\ref{lenseq-F}) is rearranged as 
\begin{align}
&D_S \sin\beta \cos(\hat\alpha -\theta) 
\notag\\
=& 
\cos\beta [D_L \sin\theta + (D_L - D_S) \sin(\hat\alpha - \theta)] . 
\label{lenseq-F2}
\end{align}
By noting a relation as $D_L - D_S = - D_{LS}$ in the forward case, 
Eq. (\ref{lenseq-F2}) can be rewritten as 
\begin{align}
D_S \sin\beta \cos(\hat\alpha -\theta) 
= \cos\beta [D_L \sin\theta - D_{LS} \sin(\hat\alpha - \theta)] . 
\label{lenseq-F3}
\end{align}
We thus arrive at the Ohanian-Bozza equation 
\cite{Ohanian,Bozza2008}
\begin{align}
D_S \tan\beta 
= \frac{D_L \sin\theta - D_{LS} \sin(\hat\alpha - \theta)}{\cos(\hat\alpha - \theta)} . 
\label{lenseq-OB}
\end{align}

\begin{figure}
\includegraphics[width=8.6cm]{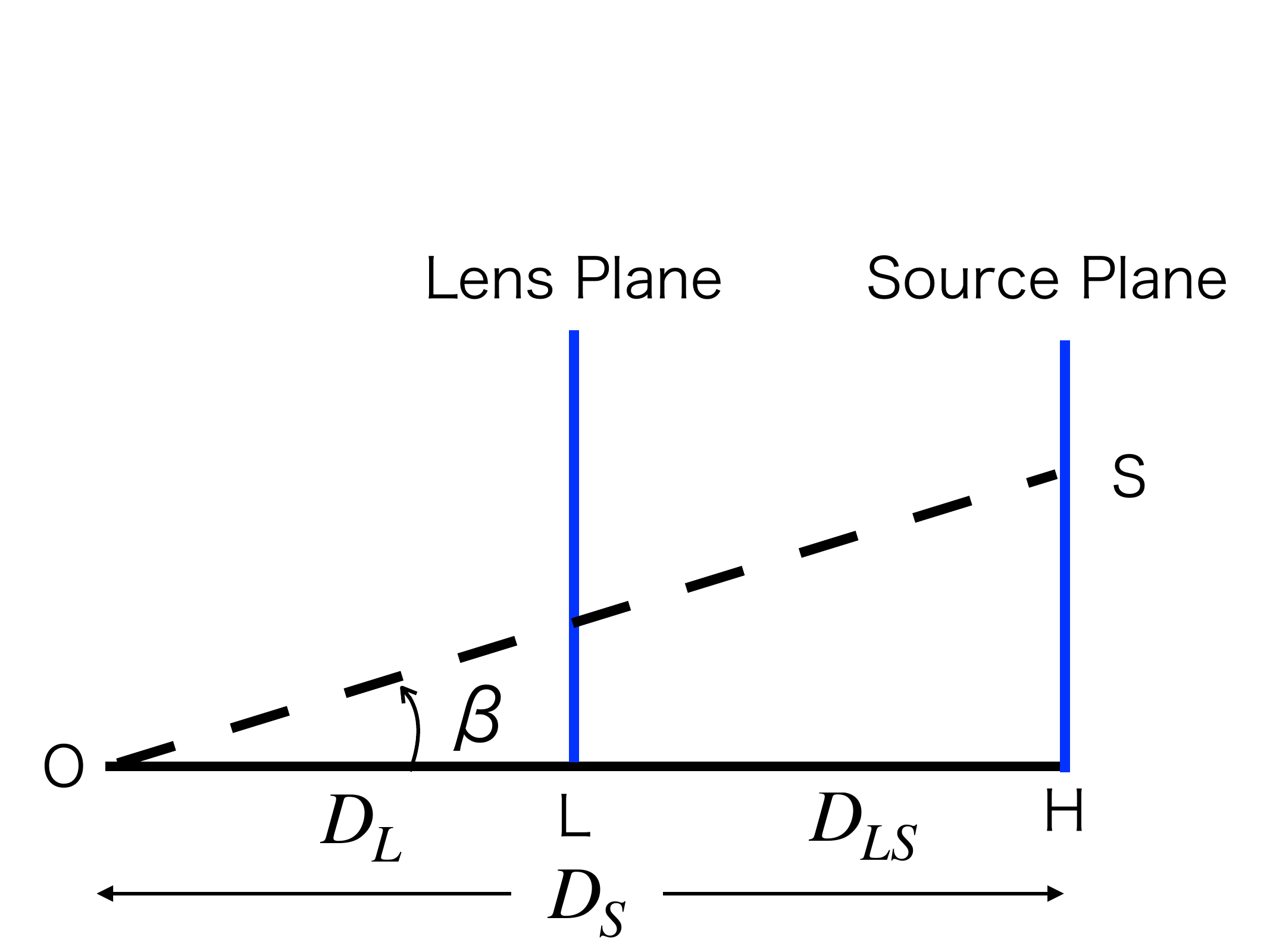}
\includegraphics[width=8.6cm]{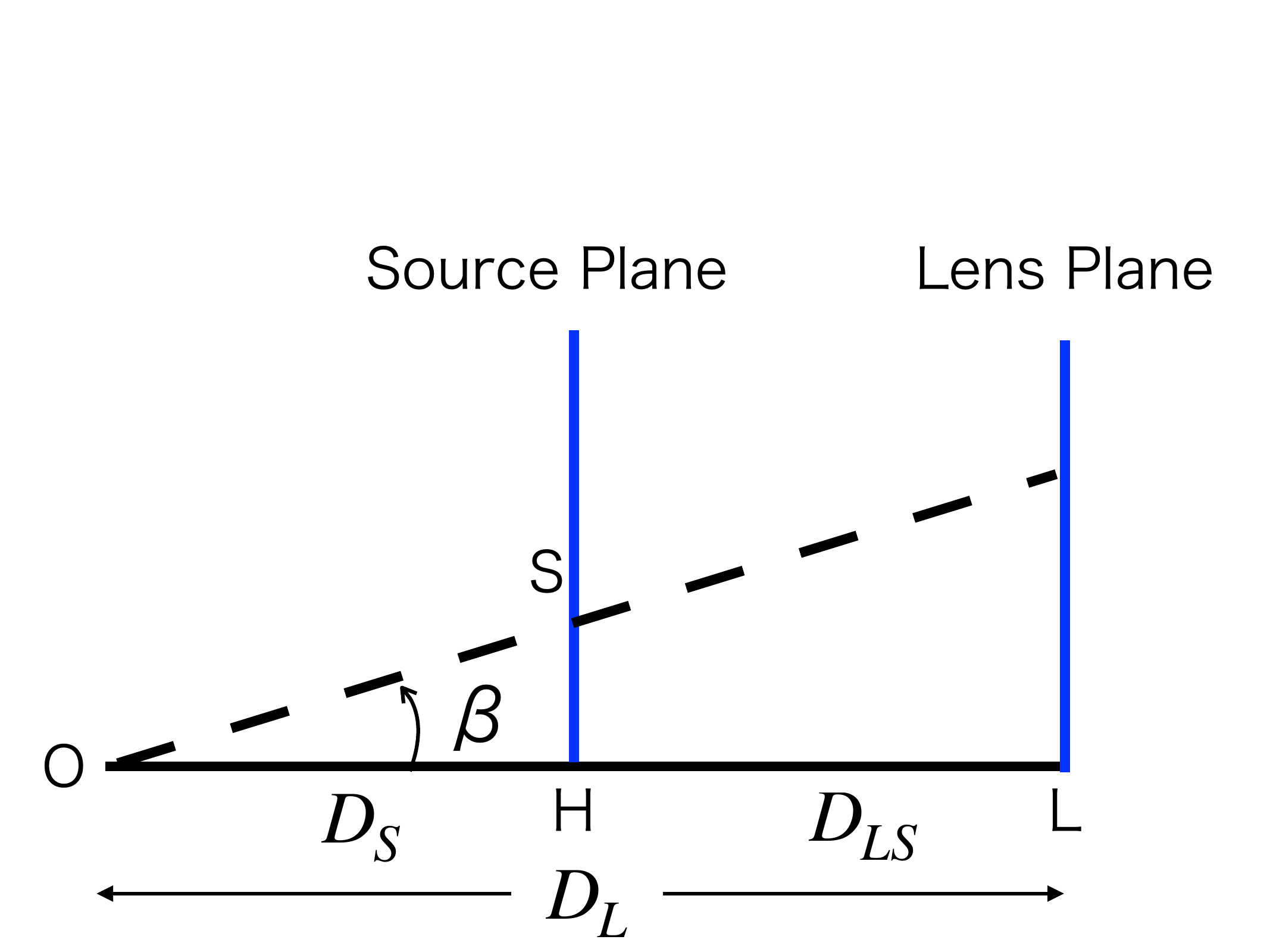}
\includegraphics[width=8.6cm]{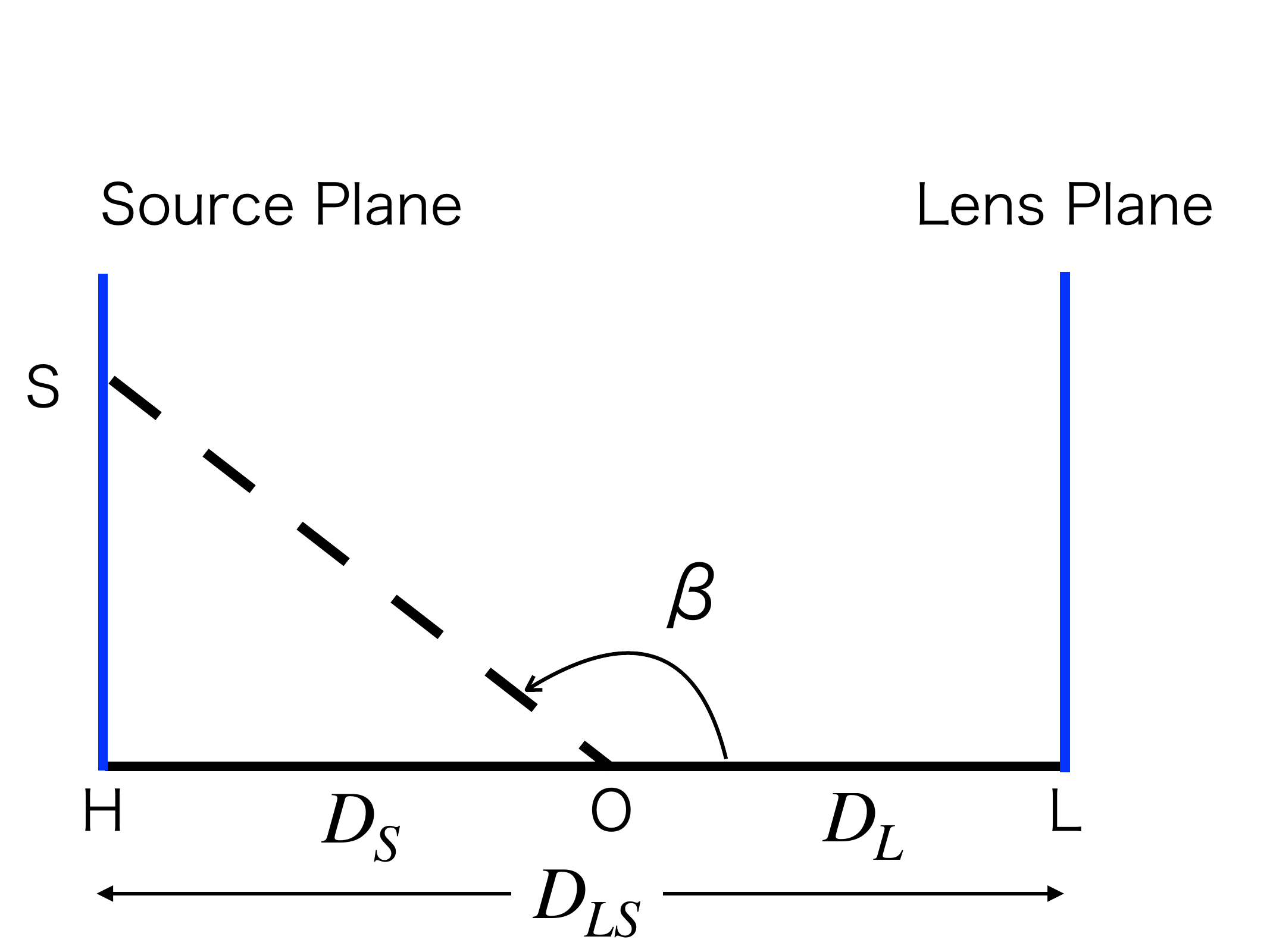}
\caption{
The lens and source planes indicated by blue (in color) solid lines. 
Top: 
A forward lens ($O$-$L$-$S$ ordering) and 
$D_S = D_L + D_{LS}$ in the flat background. 
Middle:
A mirror lens ($O$-$S$-$L$ ordering) and 
$D_L = D_S + D_{LS}$ in the flat background. 
Bottom:
A retro lens ($S$-$O$-$L$ ordering) and 
$D_{LS} = D_L + D_S$ in the flat background. 
}
\label{fig-Mirror}
\end{figure}

\subsection{Mirror configuration}
Next, let us turn to the mirror configuration, where the source is between the observer and lens. So in the Euclidean background,
$D_L = D_S + D_{LS}$. 
From the length of a line $OH$, 
$D_S = d_S \cos\beta$, and by substituting this relation into $d_S$ in Eq. (\ref{lenseq}), 
we obtain
\begin{align}
D_S \sin(\hat\alpha -\theta + \beta) 
= D_L \cos\beta [\sin\theta + \sin(\hat\alpha - \theta)] , 
\label{lenseq-M}
\end{align}
where 
$d_L = D_L$ is used.  This equation is identical to Eq. (\ref{lenseq-F}) for a forward lens. However, Eq. (\ref{lenseq-M}) cannot yield the Ohanian-Bozza equation 
\cite{Ohanian,Bozza2008}: rearranging Eq. (\ref{lenseq-M}), we have
\begin{align}
&D_S \sin\beta \cos(\hat\alpha -\theta) 
\notag\\
=& 
\cos\beta [D_L \sin\theta + (D_L - D_S) \sin(\hat\alpha - \theta)] . 
\label{lenseq-M2}
\end{align}
Then from $D_L - D_S = D_{LS}$ in the mirror case, 
Eq. (\ref{lenseq-M2}) becomes 
\begin{align}
D_S \tan\beta 
= \frac{D_L \sin\theta + D_{LS} \sin(\hat\alpha - \theta)}{\cos(\hat\alpha - \theta)} . 
\label{lenseq-M3}
\end{align}
This is almost the same as Eq. (\ref{lenseq-OB}) 
but with the opposite sign in front of $D_{LS}$. 
The difference in the sign is due to the difference 
between the forward and mirror lenses.

\subsection{Retro configuration}
The retro configuration has the observer in between the lens and source. Thus, in the Euclidean background, we have
$D_{LS} = D_L + D_S$. 
From the length of a line $OH$, 
$D_S = - d_S \cos\beta$, 
where we note $\cos\beta < 0$ 
in the retro case. By substituting this relation into $d_S$ in Eq. (\ref{lenseq}), 
we obtain
\begin{align}
D_S \sin(\hat\alpha -\theta + \beta) 
= - D_L \cos\beta [\sin\theta + \sin(\hat\alpha - \theta)] , 
\label{lenseq-R}
\end{align}
where 
$d_L = D_L$ is used.  
This equation is almost the same as 
Eqs . (\ref{lenseq-F}) and (\ref{lenseq-M}) 
but with the minus sign in the right-hand side. Now Eq. (\ref{lenseq-R}) can be rearranged as follows,
\begin{align}
&D_S \sin\beta \cos(\hat\alpha -\theta) 
\notag\\
=& 
- \cos\beta [D_L \sin\theta + (D_L + D_S) \sin(\hat\alpha - \theta)] . 
\label{lenseq-R2}
\end{align}
Since $D_L + D_S = D_{LS}$ in the retro case,  
Eq. (\ref{lenseq-R2}) becomes 
\begin{align}
D_S \tan\beta 
= - \frac{D_L \sin\theta + D_{LS} \sin(\hat\alpha - \theta)}{\cos(\hat\alpha - \theta)} . 
\label{lenseq-R3}
\end{align}
This is almost the same as Eq. (\ref{lenseq-OB}) 
but with the two opposite signs in the right-hand side. 
The difference in signs reflects the difference in 
the ordering of $O$, $L$, and $S$.

Given these lens equations for the three configurations, we shall now derive suitable small angle approximations.

\section{Small angle approximations and comparisons}
\subsection{Small angle approximations}
First, we discuss a nearly coaligned (paraxial) forward configuration, by using small angle approximations 
($|\beta |$, $|\theta |$, $|\hat\alpha | \ll 1$). 
$O(2)$ and $O(3)$ mean 
second-order and third-order terms in small angles, 
respectively. 
Then, Eq. (\ref{lenseq}) becomes 
\begin{align}
\beta = \theta - \frac{d_S - d_L}{d_S} \hat\alpha + O(3) .  
\label{lenseq-small-forward}
\end{align}
Approximately, 
$d_{LS} = d_S - d_L$. 
Hence, 
\begin{align}
\beta 
&= \theta - \frac{d_{LS}}{d_S} \hat\alpha + O(3) 
\notag\\
&= \theta - \frac{D_{LS}}{D_S} \hat\alpha + O(3),    
\label{lenseq-small-forward2}
\end{align}
where $d_{LS} = D_{LS} + O(2)$ and $d_S = D_S + O(2)$ 
are used in the second line. 
Eq. (\ref{lenseq-small-forward2}) 
recovers a conventional lens equation \cite{SEF, Petters, Dodelson, Keeton}, as expected.

It may be observed that 
Eq. (\ref{lenseq-small-forward2}) can also be derived directly from a forward lens equation in the form of Eq. (\ref{lenseq-OB}), 
where we use 
$\tan\beta = \beta + O(3)$, 
$\sin\theta = \theta + O(3)$, 
$\sin(\hat\alpha - \theta) = \hat\alpha - \theta + O(3)$ 
and 
$\cos(\hat\alpha - \theta) = 1 + O(2)$.

Next, let us consider a nearly coaligned mirror configuration, with 
$\hat\alpha \sim (2 n - 1) \pi$ 
for integer $n$, and small angle approximations $|\beta | \ll 1$, $|\theta | \ll 1$,  
$|\gamma - \pi| \ll 1$, 
and 
$|\hat\alpha - (2 n - 1) \pi| \ll 1$, 
for some integer $n$. In the middle panels 
of Figures \ref{fig-Ohanian} and 
\ref{fig-Ohanian-2},  
the light ray is clockwise 
and thus $\hat\alpha \sim -\pi$, 
which corresponds to $n = 0$. 
In the top panel of Figure \ref{fig-Ohanian-3}, 
on the other hand, 
the light ray is counterclockwise and thus $\hat\alpha \sim +\pi$, 
which means $n = 1$.

It is convenient to introduce a small angle 
$\varepsilon \equiv \hat\alpha - (2n -1) \pi$. 
Then, we find 
$\sin(\hat\alpha -\theta + \beta) 
= - \varepsilon + \theta -\beta + O(3)$, 
and 
$\sin (\hat\alpha - \theta) = \theta - \varepsilon + O(3)$, 
both of which are substituted into Eq. (\ref{lenseq}). 
We obtain 
\begin{align}
\beta 
&= 
\frac{d_S- 2 d_L}{d_S} \theta 
+ \frac{d_L - d_S}{d_S} \varepsilon + O(3) 
\notag\\
&= 
- \left(1 + \frac{2 D_{LS}}{D_S}\right) \theta 
+ \frac{D_{LS}}{D_S} \varepsilon + O(3) ,
\label{lenseq-small-mirror}
\end{align}
where we used 
$d_L = D_L$, 
$d_S = D_S + O(2)$, 
$d_{LS} = D_{LS} + O(2)$, 
and 
$D_L = D_S + D_{LS}$ 
in the second line.

It is worthwhile to mention that 
Eq. (\ref{lenseq-small-mirror}) can be derived directly
also a mirror lens equation in the form of Eq. (\ref{lenseq-M3}), 
where we use 
$\tan\beta = \beta + O(3)$, 
$\sin\theta = \theta + O(3)$, 
$\sin(\hat\alpha - \theta) = \hat\alpha - \theta + O(3)$ 
and 
$\cos(\hat\alpha - \theta) = - 1 + O(2)$.

Finally, consider a nearly coaligned retro configuration, where 
$\hat\alpha \sim (2 n - 1) \pi$ 
with integer $n$. Noting that $\beta \sim \pi$ 
in the retro case, the small angle approximations are
$|\beta - \pi | \ll 1$, 
$|\theta | \ll 1$. 
$|\gamma - \pi| \ll 1$, 
and 
$|\hat\alpha - (2 n - 1) \pi| \ll 1$ 
for some integer $n$. 
Once again, in the bottom panels 
of Figures \ref{fig-Ohanian} and 
\ref{fig-Ohanian-2},  
the light ray is clockwise and thus $\hat\alpha \sim -\pi$, which corresponds to $n = 0$. 
On the other hand, in the bottom panel of Figure \ref{fig-Ohanian-3}, the light ray is counterclockwise and so $\hat\alpha \sim +\pi$, 
which leads to $n = 1$.

It is convenient to 
introduce small angles 
$\beta_R \equiv \pi -\beta$ 
($|\beta_R| \ll 1$), 
and 
$\varepsilon \equiv \hat\alpha - (2n -1) \pi$ 
($|\varepsilon| \ll 1$).
Then, we find 
$\sin(\hat\alpha -\theta + \beta) 
= \varepsilon - \theta -\beta_R + O(3)$, 
and 
$\sin (\hat\alpha - \theta) = \theta - \varepsilon + O(3)$, 
both of which are substituted into Eq. (\ref{lenseq}), yielding
\begin{align}
\beta_R 
&= 
- \frac{d_S + 2 d_L}{d_S} \theta 
+ \frac{d_L + d_S}{d_S} \varepsilon + O(3) 
\notag\\
&= 
\left(1 - \frac{2 D_{LS}}{D_S}\right) \theta 
+ \frac{D_{LS}}{D_S} \varepsilon + O(3) ,
\label{lenseq-small-retro}
\end{align}
where we used 
$d_L = D_L$, 
$d_S = D_S + O(2)$, 
$d_{LS} = D_{LS} + O(2)$, 
and 
$D_{LS} = D_L + D_S$ 
in the second line.

Eq. (\ref{lenseq-small-retro}) can be derived directly also from a retro lens equation in the form of Eq. (\ref{lenseq-R3}), 
where we use 
$\tan\beta = -\beta_R + O(3)$, 
$\sin\theta = \theta + O(3)$, 
$\sin(\hat\alpha - \theta) = -\varepsilon + \theta + O(3)$ 
and 
$\cos(\hat\alpha - \theta) = - 1 + O(2)$. Note that 
Eqs. (\ref{lenseq-small-mirror}) 
and (\ref{lenseq-small-retro}) take 
similar forms but $\beta_R = \pi -\beta$.

\subsection{Comparisons with other lens equations}
Let us now briefly discuss comparisons of the lens equations derived in the previous section with other relevant lens equations from the literature, beginning with the forward configuration.

A relationship between the Ohanian-Bozza equation 
and the Virbhadra-Ellis (VE) equation 
\cite{VE} 
has recently been pointed out 
\cite{Kudo2025}. 
It is worthwhile to mention that 
the deflection angle used in the VE equation 
is not the angle difference between asymptotes 
(See Figure \ref{fig-VE}).
The VE equation can be derived 
from Eq. (\ref{lenseq-OB}) by introducing the angle difference for the deflection angle of light, as described in Appendix A. See also Eq. (13) in Reference \cite{Kudo2025} for the relationship between the asymptotic angle difference and 
the deflection angle used in the VE equation.

Next, the lens equation for the mirror configuration in the small angle approximation
Eq. (\ref{lenseq-small-mirror}) agrees with the small angle limit of Eq. (17) in Reference \cite{Yu2021}. This work considers a mirror configuration with $D_{LS}/D_S \ll 1$ in our terminology and notation, 
for which 
Eq. (17) in Reference \cite{Yu2021} reads 
\begin{align}
\beta = \theta_Y - \frac{D_{LS}}{D_S} \varepsilon + O(3) . 
\label{lenseq-small-Yu}
\end{align} 
Here, $\theta_Y$ denotes the image angle but with the opposite sign of $\beta$,  and hence $\theta_Y = - \theta$. In the limit as $D_{LS}/D_S \to 0$, 
Eq. (17) agrees with Eq. (\ref{lenseq-small-Yu}).

On the other hand, Eq. (1) for the mirror in Reference \cite{Eiroa2005} is expanded in small angle approximations as 
\begin{align}
\beta = \theta - \frac{D_S}{D_L} \varepsilon + O(3) ,  
\label{lenseq-mirror-Eiroa}
\end{align}
and $c_3 = D_S/D_L$ is chosen for the mirror case in the current notation. Eq. (\ref{lenseq-small-mirror}) cannot support Eq. (\ref{lenseq-mirror-Eiroa}), since the distance ratio in Eq. (\ref{lenseq-small-mirror}) is different from that in Eq. (\ref{lenseq-mirror-Eiroa}).

Similarly, Eq. (\ref{lenseq-R3}) does not support a retro lens equation as Eq. (1) in Reference \cite{Eiroa2005}, where $c_3 = D_S/D_{LS}$ in our notation for the retro case.

\section{Mimicks}
\subsection{Setup}
Since gravitational lensing generally poses an inverse problem, whereby lens and source parameters are to be inferred from lensing observables, it is interesting to ask whether physically different configurations can give rise to the same lensing observables under certain conditions. To address this question, we shall now examine whether forward, mirror and retro configurations can reproduce the same image positions ($\theta$) for a fixed lens model (that is, a given $\hat\alpha(\theta)$) but unknown source position (at $d_S,\beta$), and refer to such a situation as a {\it mimick}.

\begin{figure}
\includegraphics[width=8.6cm]{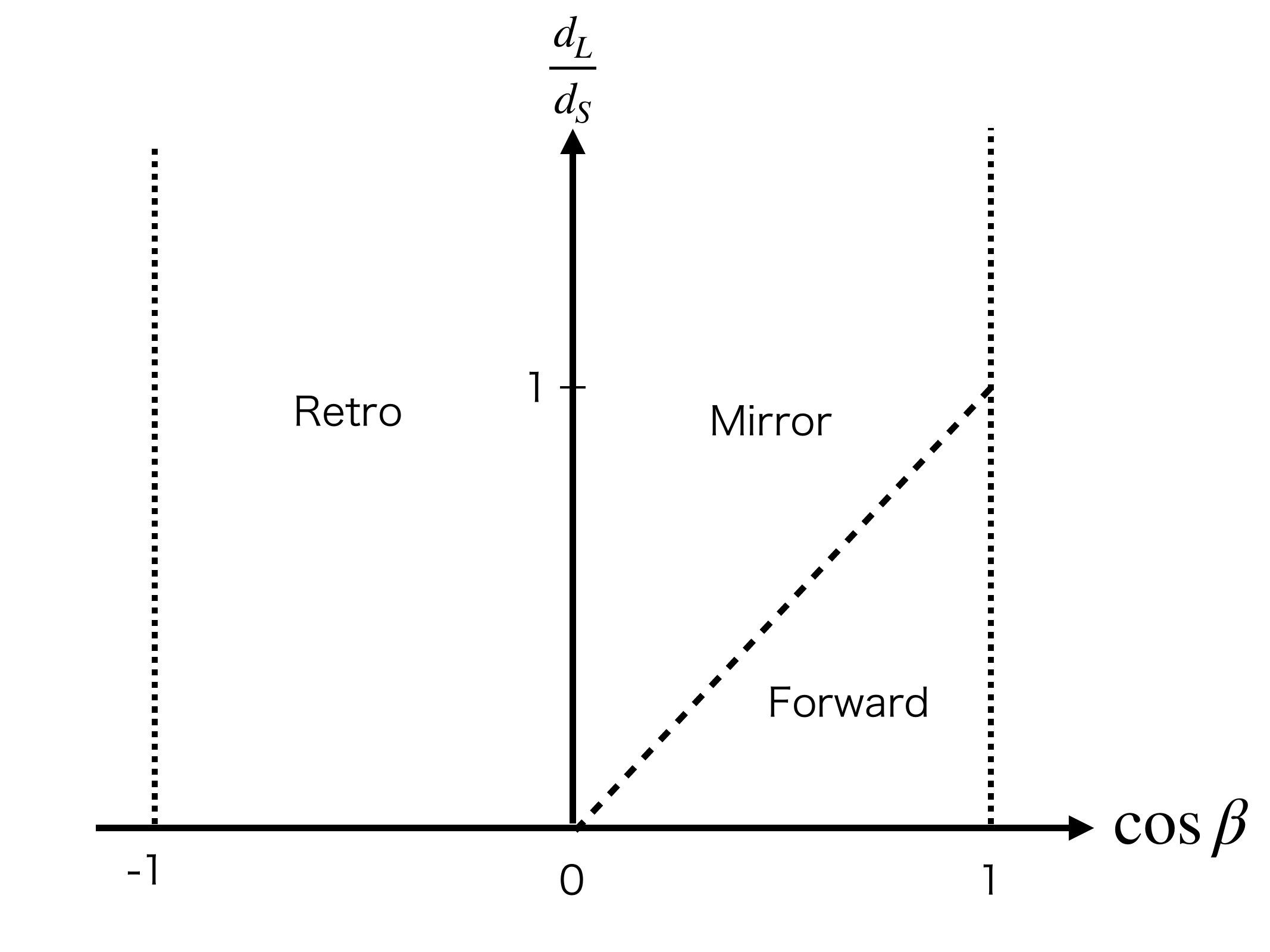}
\caption{
Allowed regions of forward, mirror and retro configurations. 
The horizontal and vertical axes denote 
$\cos\beta$ and $d_L/d_S$, respectively. 
The distances $d_L$ and $d_S$ are positive, 
which leads to $d_L / d_S > 0$. 
Hence, only the upper half plane in the $\cos\beta - d_L/d_S$ plane 
makes sense. 
The horizontal position is bounded by $-1 \leq \cos\beta \leq 1$ . 
The dashed line as $d_L / d_S = \cos\beta$ denotes the boundary 
between the forward lens and the mirror one. 
}
\label{fig-FMR}
\end{figure}

Let us begin by defining the allowed regions of $\{\cos\beta, d_L/d_S\}$ for forward, mirror, and retro configurations in general: 
\begin{enumerate}
\item Forward: $D_L < D_S$, where $D_S = d_S \cos\beta$. So the condition is $\cos\beta \geq 0$ and $d_L/d_S < \cos\beta$.
\item Mirror: $D_L > D_S$, where $D_S = d_S \cos\beta$. So the condition is $\cos\beta \geq 0$ and $d_L/d_S > \cos\beta$. 
\item Retro: $D_S = - d_S \cos\beta$, where $D_S > 0$ and $d_S > 0$. So the condition is $\cos\beta < 0$. 
\end{enumerate}
Note that the distance ratio $d_L/d_S$  in the retro lensing can be an arbitrary positive number. These conditions are illustrated in Figure \ref{fig-FMR}.

As before, we also assume that observer and source are in the asymptotically flat region of our lens (that is, $d_L, d_{LS} \gg M$ for the lens mass $M$), such that the asymptotic deflection angle of light can be expressed in terms of a known integral from the closest distance to the infinity (cf. \cite{SEF}). This also implies that $\hat\alpha$ does not depend on $d_L$ nor $d_{LS}$. Note, however, that $d_S$ can be small even for an asymptotic observer and source (e.g., in a mirror or retro configuration). Moreover, since one image is generally not sufficient to infer whether gravitational lensing has occurred, we shall assume that two distinct image positions are observed. For example, these could be primary and secondary images of a Schwarzschild lens, or higher relativistic images.

We shall now show that mimicks, in this sense, generically do not occur.

\subsection{No-go for mimicks}
Given the assumptions, we note first of all that a retro configuration would also produce a direct unlensed image on the opposite side of the lens, so it is clear that this cannot mimick the forward nor the mirror configuration, where both images occur on the same side of the lens. Of course, this argument would not apply in the mirror case. So the remaining task is to investigate whether a forward-mirror mimick is possible.

To this end, we rearrange the master equation Eq. (\ref{lenseq}),
\begin{align}
a \sin(\hat\alpha - \theta) -b \cos(\hat\alpha - \theta) 
+ \sin\theta = 0 ,
\label{lenseq-ab}    
\end{align}
and introduce
\begin{align}
a &\equiv 1 - x y , 
\label{a}
\\
b & \equiv y \sqrt{1 - x^2} ,
\label{b}
\end{align}
for $x \equiv \cos\beta$ and $y \equiv d_S/d_L$. Recall that we have $\beta>0$ by spherical symmetry and regularity. Thus, $\sin\beta = \sqrt{1 -x^2}$, and $y$ must be positive, leading to $b > 0$ from Eq. (\ref{b}). Now let the two image positions be denoted by $\theta_1$ and $\theta_2$. Then Eq. (\ref{lenseq-ab}) can be rewritten in matrix form as 
\begin{align}
A
\begin{pmatrix}
1 - xy \\
y \sqrt{1 - x^2}
\end{pmatrix}
=
- 
\begin{pmatrix}
\sin \theta_1 \\
\sin \theta_2 
\end{pmatrix} ,
\label{lenseq-matrix}    
\end{align}
where $\hat\alpha_1$ and $\hat\alpha_2$ are the deflection angles for $\theta_1$ and $\theta_2$, respectively, and the matrix $A$ is defined as 
\begin{align}
A \equiv 
\begin{pmatrix}
\sin(\hat\alpha_1 - \theta_1) & - \cos(\hat\alpha_1 - \theta_1) \\
\sin(\hat\alpha_2 - \theta_2) & - \cos(\hat\alpha_2 - \theta_2) 
\end{pmatrix} .
\label{A}
\end{align}
First, suppose that $\det A \neq 0$. Then Eq. (\ref{lenseq-matrix}) leads to a unique pair of $(1 - xy, y \sqrt{1 - x^2})$ for fixed $\theta_1$,$\theta_2$ and fixed $\hat\alpha_1$,$\hat\alpha_2$, by assumption. From Eq. (\ref{a}), we obtain $x = (1-a)/y$, where $y \neq 0$ is used. By substituting this into $x$ in Eq. (\ref{b}), we find 
$y^2 = (1-a)^2 + b^2$.  
Hence, $y$ is obtained as
\begin{align}
y = \sqrt{(1-a)^2 + b^2} , 
\label{y}
\end{align}
where $y > 0$ is used. Substituting this into Eq. (\ref{a}) leads to 
\begin{align}
x = \frac{1 -a}{\sqrt{(1-a)^2 + b^2}} .
\label{x}
\end{align}
Thus, we find that the source direction $\beta$ and the distance ratio $d_S/d_L$ are determined uniquely from the positions of the two lensed images by Eqs. (\ref{y}) and (\ref{x}). In other words, mimicks are impossible in this case.

Next, suppose that $\det A = 0$. Here, we make use of
$\det A = - \sin(\hat\alpha_1 - \hat\alpha_2 - \theta_1 + \theta_2)$, noting that
$\det(A) = 0$ is equivalent to 
$\hat\alpha_1 - \hat\alpha_2 - \theta_1 + \theta_2 = N \pi$, 
where $N$ is an integer. 
By using Eq. (\ref{eq-Ohanian}), 
this is rearranged as 
\begin{align}
\bar\theta_1 - \bar\theta_2 = N \pi , 
\label{detA}
\end{align}
where $\bar\theta_1$ and $\bar\theta_2$ 
denote $\bar\theta$ for the two images, and we use the fact that $\gamma$ is the same for them.

\begin{figure}
\includegraphics[width=8.6cm]{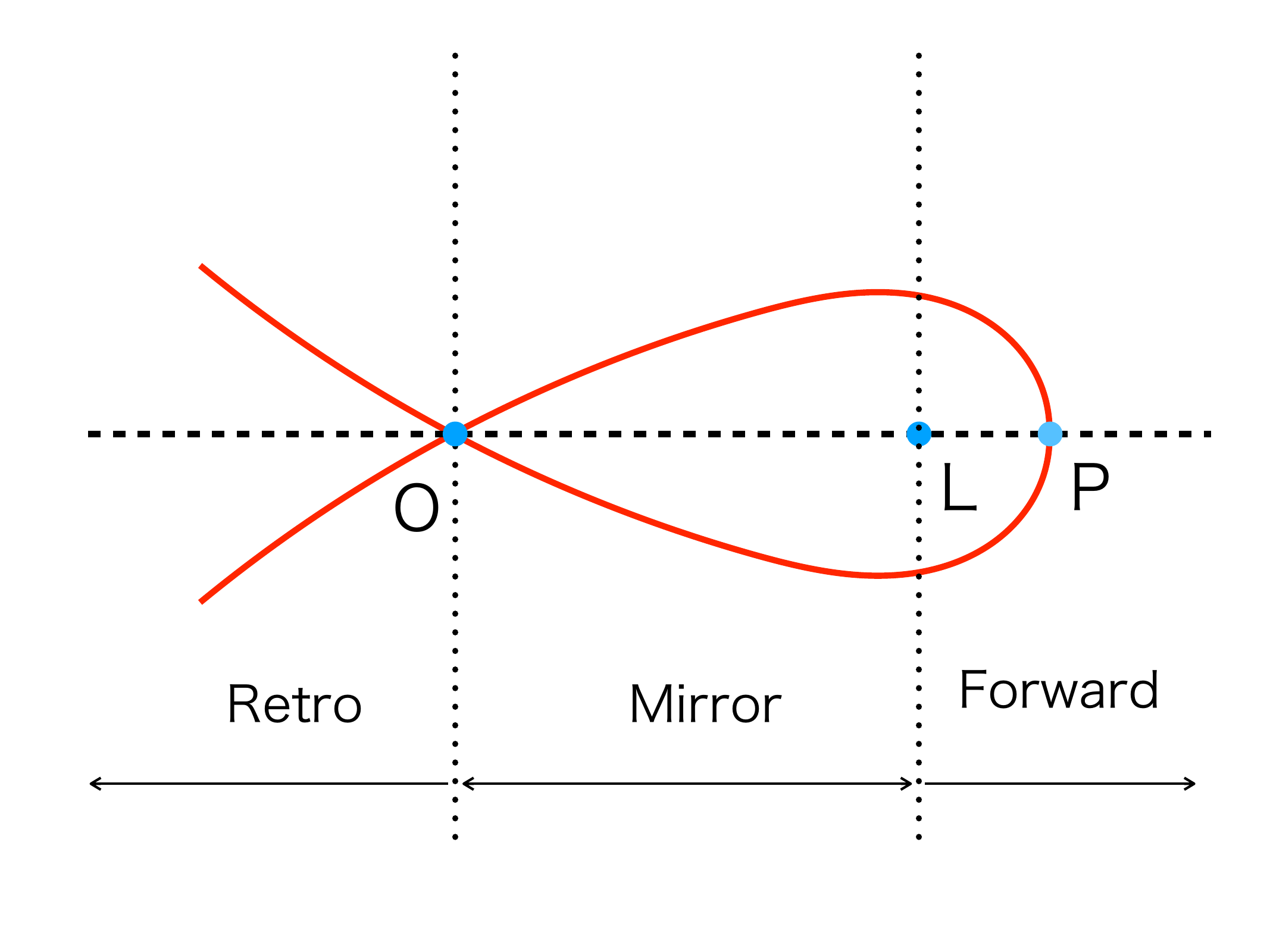}
\caption{
A special case of $\det A =0$. 
The loop trajectory (red in color) is a light ray around the lens $L$. In a static and spherically symmetric spacetime, the trajectory has axial symmetry with respect to OL. The observer is located at the self-intersection point. 
}
\label{fig-DetA}
\end{figure}

Now if $N$ is an even number, tangents of the two light rays at the source are the same. This contradicts our assumption that two different images are observed. If $N$ is an odd number, the distances of closest approach to $L$ for $\theta_1$ and $\theta_2$ are across the source $S$ from each other. For the forward configuration, this situation would require the source to be located close to the lens (see Fig. \ref{fig-DetA}). So this case is excluded since the proximity requirement contradicts our assumption that $d_{LS} \gg M$.

The mirror case needs to be considered more carefully. From the middle panel of Figure \ref{fig-Mirror}, it is apparent that one image is direct unlensed, whereas the other one is strongly deflected, so an odd $N$ appears possible. However, we shall now see that this situation does not arise generically. Indeed, given Eq. (\ref{lenseq-ab}) for two images, 
\begin{align}
&a \sin(\hat\alpha_1 - \theta_1) -b \cos(\hat\alpha_1 - \theta_1) 
+ \sin\theta_1 = 0 ,
\label{lenseq-ab1} 
\\
&a \sin(\hat\alpha_2 - \theta_2) -b \cos(\hat\alpha_2 - \theta_2) 
+ \sin\theta_2 = 0,
\label{lenseq-ab2} 
\end{align}
and noting that $\bar\theta_1 - \bar\theta_2 = N\pi$ is equivalent to $\hat\alpha_2 - \theta_2 = \hat\alpha_1 - \theta_1 - N\pi$, we find that  
Eq. (\ref{lenseq-ab2}) for odd $N$ becomes 
\begin{align}
a \sin(\hat\alpha_1 - \theta_1) -b \cos(\hat\alpha_1 - \theta_1) 
- \sin\theta_2 = 0 ,
\label{lenseq-ab3} 
\end{align}
Now by comparing Eqs. (\ref{lenseq-ab1}) and (\ref{lenseq-ab3}), 
we obtain $\sin\theta_1 = - \sin\theta_2$, 
which implies that the source is exactly on the optical axis $OL$. But this results in singular images by spherical symmetry (e.g., an Einstein ring), which are excluded by our regularity assumption.

Finally, consider the special case of $O$ located at a self-intersection point of the light ray, as illustrated in Figure \ref{fig-DetA}. When $S$ is put at an arbitrary point between $O$ and the lens plane on this light ray (that is, in the zone bounded by the two vertical dotted lines in the figure), 
$|\bar\theta_1 - \bar\theta_2| = \pi$, 
which leads to $\det A = 0$. Thus, Eq. (\ref{lenseq-matrix}) cannot distinguish 
the location of $S$. This special case leading to regular images with fine-tuned $\theta_2 = - \theta_1$ is excluded as non-generic.
Moreover, the forward configuration in Figure \ref{fig-DetA} is beyond the scope of this paper, 
because $D_{L}$ is comparable to the distance of closest approach and so $S$ is not in the asymptotic region as assumed.

As a result, forward, mirror and retro 
configurations cannot mimick each other under the given conditions.

\begin{figure}
\includegraphics[width=8.6cm]{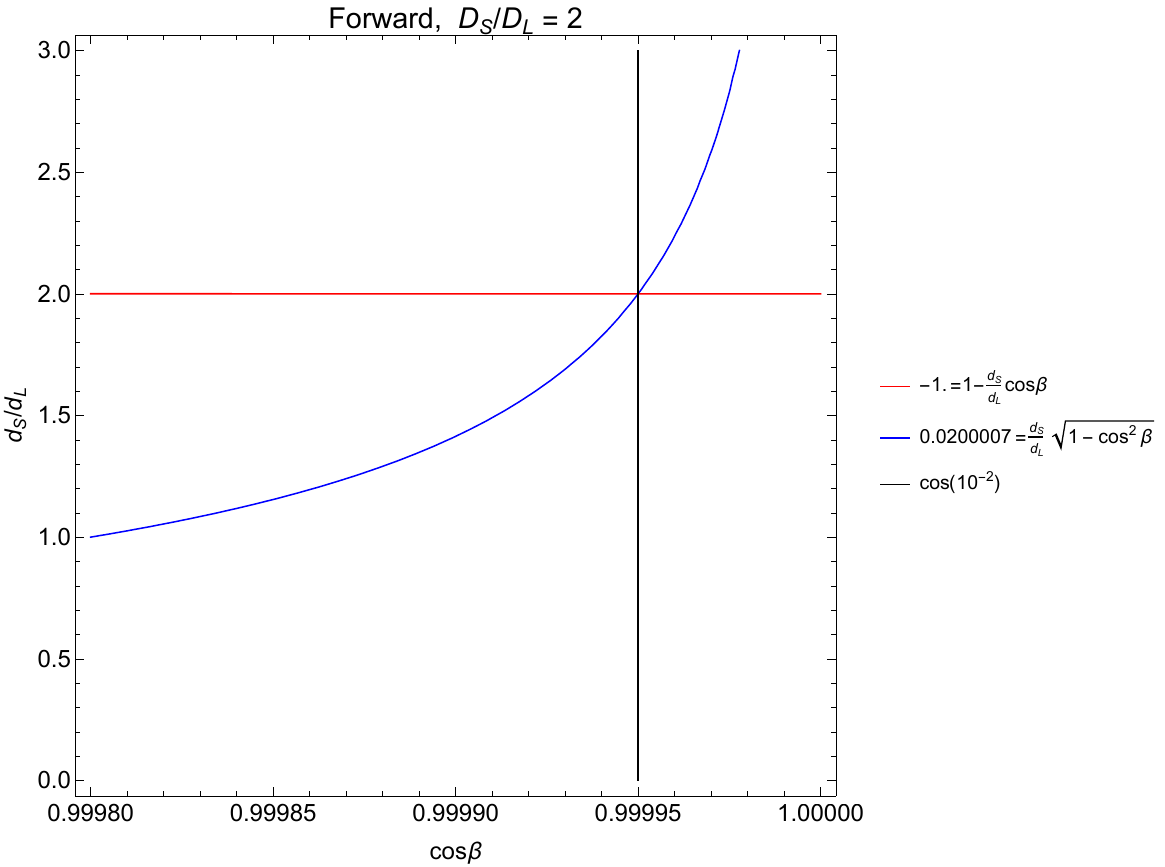}
\includegraphics[width=8.6cm]{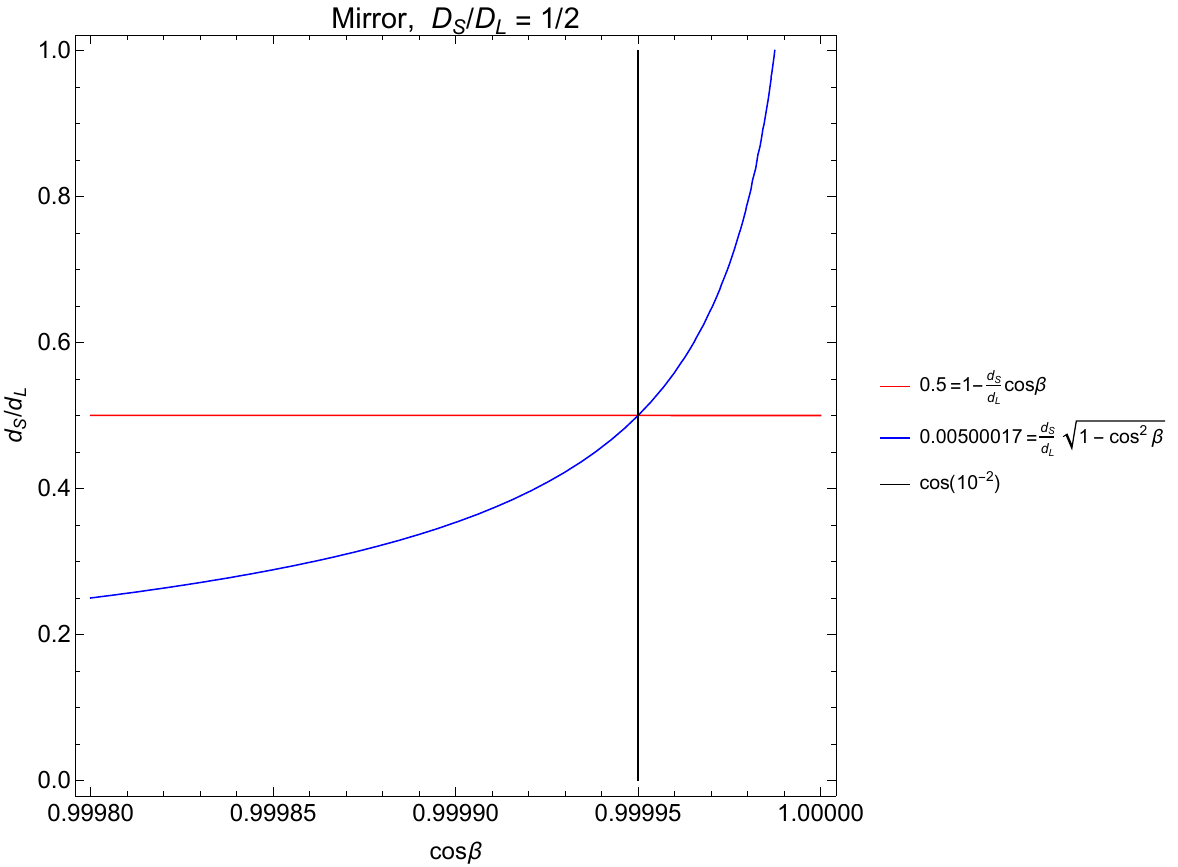}
\includegraphics[width=8.6cm]{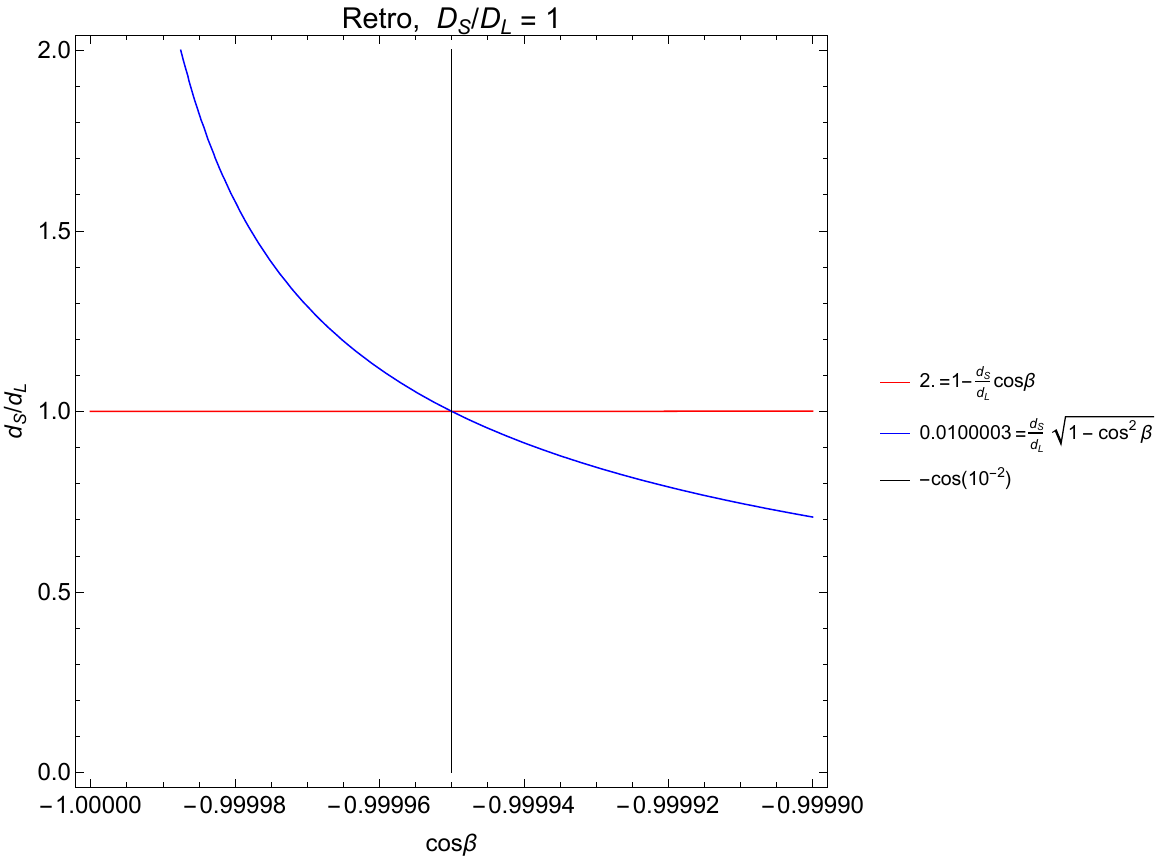}
\caption{
Equations (\ref{a}) and (\ref{b}) in the $x$-$y$ plane 
for forward, mirror and retro configurations. 
The horizontal axis denotes $x = \cos\beta$ and the vertical one 
means $y = d_S/d_L$. 
The vertical black line indicates the value of $\cos\beta$ 
at the intersection of the blue and red curves. 
Top: A forward lens with $\beta = 10^{-2}$ radian, 
for which the primary image position is $\theta=24.3035$ microarcsec.
Middle: A mirror lens with $\beta = 10^{-2}$ radian, 
for which the primary image position is $\theta=25.0156$ microarcsec.
Bottom: A retro lens with $\beta_{R} = 10^{-2}$ radian, 
for which the primary image position is $\theta=25.0195$ microarcsec.
}
\label{fig-xy}
\end{figure}

\subsection{Numerical examples}
Having established in the previous subsection that there exists only one pair $(x, y)$ for a given $(a, b)$, let us first discuss a numerical example to illustrate this point.

We assume an idealized Schwarzschild lens based on Sgr A${}^*$, with mass $4 \times 10^6 M_{\odot}$ and distance $8$ kpc, and adopt Eq. (261) of Chandrasekhar \cite[p. 132]{Chandrasekhar} for the integral form of the deflection angle. Since the coefficients $a$ and $b$ are dependent upon configuration, especially through the distance ratio $d_S/d_L$, Eq. (\ref{lenseq-ab}) admits three types of solutions, as described above. For definiteness, we consider forward, mirror, and retro configurations with $D_S/D_L = 2$, $D_S/D_L = 0.5$, and $D_S/D_L = 1$, respectively.

Starting from a source position at $\beta = 10^{-2}$ radian in the given forward configuration, we find numerical values for $a$ and $b$ from (\ref{a}) and (\ref{b}). Similarly, we consider $\beta = 10^{-2}$ radian for the mirror configuration, and $\beta_R = 10^{-2}$ radian for the retro configuration. The primary image positions are determined to be $\theta = 24.3035$ microarsec for forward, $\theta = 25.0156$ microarcsec for mirror, and $\theta = 25.0195$ microarcsec for the retro configuration.

To examine whether another source position can reproduce the same values of $a$ and $b$, we plot Eqs. (\ref{a}) (red in color) and (\ref{b}) (blue in color) in Figure \ref{fig-xy}. As seen from the Figure, the red curves are almost flat. To be more precise, they are monotonically decreasing in the top and middle panels, while they increase monotonically in the bottom panel. These plots show that there is only one solution to Eq. (\ref{lenseq-ab}) for each configuration, as expected.

Finally, let us discuss another numerical example to show how relativistic images can serve to break the degeneracy between different lensing configurations.

For this example, we assume forward, mirror, and retro configurations for a Schwarzschild lens as above, but now with $M/d_L = 10^{-5}$. Let $\theta_p$ denote the primary image position $\theta_{p1}$ the relativistic primary image position, corresponding to a looping light ray. When $\beta = 1$ arcsec is chosen for the forward lens, we find $\theta_p = 925.99142$ arcsec. As shown in Table \ref{table-FM}, mirror and retro configurations can be found for different $\beta$ which reproduce the same $\theta_p$. However, the corresponding relativistic $\theta_{p1}$ differ.
Thus, mirror and retro cannot fully mimick the forward configuration. 

\begin{table}[h]
\caption{
Lensed images in forward, mirror and retro configurations. 
$\theta_p$ and $\theta_{p1}$ denote 
the primary image and the relativistic primary image, 
respectively, in arcseconds. 
}

  \begin{center}
    \begin{tabular}{l |l|l| l}
    \hline
 &  Forward  & Mirror & Retro\\
\hline 
$\beta$ & 1    & 2776.1603 & $\pi - 2773.9929$\\
$\theta_p$ & 925.99142  & 925.99142 & 925.99142\\
$\theta_{p1}$ & 10.731297  & 10.718406 & 10.718410\\
\hline
    \end{tabular}
  \end{center}
\label{table-FM}
\end{table}

\section{Conclusion}
We have found a master equation for forward, mirror and retro configurations of gravitational lensing, in the static, spherically symmetric, and asymptotically flat case.

Using this equation, we have derived corresponding small angle approximations, and shown that forward, mirror, and retro configurations of a given lens model generically cannot mimick each other in terms of image position. In particular, relativistic images corresponding to a looping light ray play a crucial role in breaking the degeneracy at the level of the primary image.

We expect that the master lens equation introduced in this paper is also applicable to a light ray on the equatorial plane of a stationary, axisymmetric, and asymptotically flat spacetime, when a suitable definition of the deflection angle of light is employed. In this case, of course, the deflection angle of light would be different for clockwise and counter-clockwise light rays. See e.g. \cite{Ono2017} for the deflection angle of light 
for a finite-distance observer and source
in a stationary and axisymmetric spacetime.

Thus, it may be interesting to investigate possible extensions of this master equation in future, for example for multiple lens planes. The degeneracy of mimicks may also be broken by considering other lensing observables, such as magnification ratios and time delay differences, in addition to the image positions.

\section{Acknowledgments}
We thank Yuuiti Sendouda 
for useful conversations. 
We wish to thank JGRG34 workshop participants for fruitful conversations. 
This work was supported 
in part by Japan Society for the Promotion of Science (JSPS) 
Grant-in-Aid for Scientific Research, 24K07009(H.A.).

\appendix
\section{From the forward lens equation to VE equation}
\begin{figure}
\includegraphics[width=8.6cm]{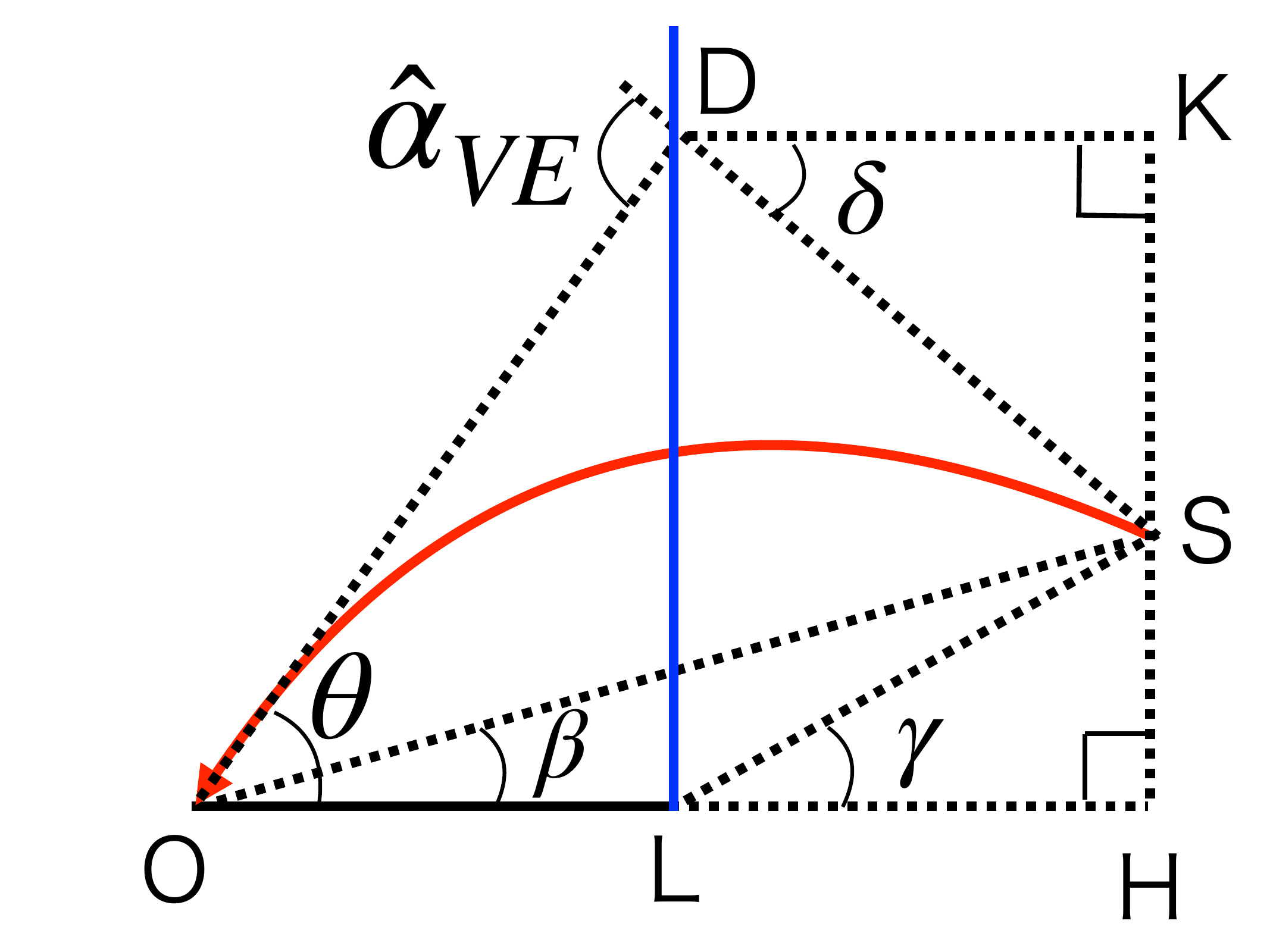}
\caption{
Lensing geometry for the VE equation, 
where the deflection of light is assumed to occur on the lens plane \cite{VE}. 
The deflection angle of light in the VE equation 
is denoted $\hat\alpha_{VE}$, and does not equal $\hat\alpha$ in the main text of this paper. Note that DK is not tangent to the light ray indicated by the solid (red in color) curve. 
The point D is the intersection between the lens plane and the ray OD tangent to the light ray at O. 
Therefore, $\hat\alpha_{VE}$ is not the angle difference between the tangents to the light ray 
at O and S. See Figure \ref{fig-Ohanian} for the geometrical meaning of $\hat\alpha$. 
}
\label{fig-VE}
\end{figure}

In this appendix, we show how the VE equation is derived from the forward lens equation in the form of Eq. (\ref{lenseq-OB}). By using $D_S\tan\beta = D_{LS}\tan\gamma$, 
Eq. (\ref{lenseq-OB}) becomes 
\begin{align}
    D_{LS}\tan\gamma = \frac{D_L \tan\theta -D_{LS}(\sin\hat\alpha - \cos\hat\alpha\tan\theta)}{\cos\hat\alpha + \sin\hat\alpha \tan\theta} , 
    \label{lenseq-OB-app}
\end{align}
which can be rearranged as 
\begin{align}
    \tan\theta = \frac{D_{LS} \sin(\hat\alpha + \gamma)}{D_L\cos\gamma + D_{LS} \cos(\hat\alpha + \gamma)} . 
    \label{OB-tan}
\end{align}
Now, the VE equation assumes that the deflection of light occurs on the lens plane. See Figure \ref{fig-VE} for illustration. From this figure, we find 
\begin{align}
   \hat\alpha_{VE} = \theta + \delta . 
\label{alpha-VE}
\end{align} 
From the length $HK = HS + SK$, 
we obtain
\begin{align}
\tan\delta = \frac{D_L}{D_{LS}}\tan\theta - \tan\gamma. 
\label{delta}
\end{align}
By substituting Eq. (\ref{delta}) into the right-hand side of 
Eq. (\ref{alpha-VE}), 
we obtain 
\begin{align}
    \tan\hat\alpha_{VE} = 
    \frac{D_S (\tan\theta - \tan\beta)}{D_{LS} + D_S \tan\beta\tan\theta - D_L \tan^2\theta} ,
    \label{VE-geometry}
\end{align}
where $D_{LS}\tan\gamma = D_S \tan\beta$ is used. 
From this, $\tan\theta$ in Figure \ref{fig-VE} is obtained as 
\begin{align}
    \tan\theta = \frac{D_S(\tan\beta\tan\hat\alpha_{VE} - 1) + \sqrt{\cal{D}}}{2D_L \tan\hat\alpha_{VE}} ,
    \label{plus-branch}
\end{align}
where we have introduced ${\cal D} \equiv (D_S)^2 (\tan\beta\tan\hat\alpha_{VE} - 1)^2 + 4D_L \tan\hat\alpha_{VE} (D_S \tan\beta + D_{LS} \tan\hat\alpha_{VE}).$
Note that 
\begin{align}
    \tan\theta = \frac{D_S(\tan\beta\tan\hat\alpha_{VE} - 1) - \sqrt{\cal{D}}}{2D_L \tan\hat\alpha_{VE}} , 
    \label{minus-branch}
\end{align}
does not express any geometry in Figure \ref{fig-VE} (see the Appendix of Reference \cite{Kudo2025} for the proof).

The left-hand side of Eq. (\ref{plus-branch}) 
must equal that of Eq. (\ref{OB-tan}). Hence, a relationship between $\hat\alpha$ and $\hat\alpha_{VE}$ 
is found,
\begin{align}
    \frac{D_{LS} \sin(\hat\alpha + \gamma)}{D_L\cos\gamma + D_{LS} \cos(\hat\alpha + \gamma)} 
    = 
    \frac{D_S(\tan\beta\tan\hat\alpha_{VE} - 1) + \sqrt{\cal{D}}}{2D_L \tan\hat\alpha_{VE}} . 
    \label{transformation}  
\end{align}
By straightforward calculations, 
it can be shown that Eq. (\ref{transformation}) is the same as Eq. (13) in Reference \cite{Kudo2025}. 
Using Eq. (\ref{transformation}) and Eq. (\ref{OB-tan}), 
we obtain 
\begin{align}
    \tan\theta - \frac{D_S(\tan\beta\tan\hat\alpha_{VE} - 1) + \sqrt{\cal{D}}}{2D_L \tan\hat\alpha_{VE}} 
    = 0. 
    \label{plus-branch-2}
\end{align}
Taking the square of Eq. (\ref{plus-branch-2}) 
does not yield the VE equation. 
We also need the minus branch, Eq. (\ref{minus-branch}), which is rearranged as 
\begin{align}
    \tan\theta - \frac{D_S(\tan\beta\tan\hat\alpha_{VE} - 1) - \sqrt{\cal{D}}}{2D_L \tan\hat\alpha_{VE}} 
    = 0 . 
    \label{minus-branch-2}
\end{align}
Multiplying Eq. (\ref{plus-branch-2}) 
by Eq. (\ref{minus-branch-2}), we arrive at Eq. (\ref{VE-geometry}). Using $D_L = D_S - D_{LS}$ 
in front of the $\tan^2\theta$ term, 
Eq. (\ref{VE-geometry}) is recast thus,  
\begin{align}
    \tan\hat\alpha_{VE} = 
    \frac{D_S (\tan\theta - \tan\beta)}
    {D_{LS}(1 + \tan^2\theta) - D_S (\tan\theta - \tan\beta) \tan\theta} . 
    \label{VE-geometry-2}
\end{align}
Now rearranging 
Eq. (\ref{VE-geometry-2}) yields 
\begin{align}
    D_S(\tan\theta - \tan\beta) 
    &= 
    \frac{D_{LS}\tan\hat\alpha_{VE} (1 + \tan^2\theta)}
    {1 + \tan\hat\alpha_{VE} \tan\theta} 
    \notag\\
    &=
    D_{LS}
    \left(\tan\theta + \frac{\tan\hat\alpha_{VE} - \tan\theta}
    {1 + \tan\hat\alpha_{VE} \tan\theta}\right) 
    \notag\\
    &=
    D_{LS}[\tan\theta + \tan(\hat\alpha_{VE} - \theta)] , 
    \label{VE-geometry-3}
\end{align}
where the addition formula of tangents has been used in the last line. Finally, Eq. (\ref{VE-geometry-3}) leads to $D_S \tan\beta = 
    D_S\tan\theta - D_{LS} [\tan\theta + \tan(\hat\alpha_{VE} - \theta)] ,
    \label{VE-equation}$
completing the proof.

\end{document}